\PassOptionsToPackage{colorlinks=true,linkcolor=blue!50!black,urlcolor=blue!50!black,citecolor=blue!50!black}{hyperref}
\documentclass[11pt,a4paper]{article}

\usepackage[margin=2.5cm]{geometry}
\usepackage{amsmath,amssymb,bm}
\usepackage{booktabs}
\usepackage{xcolor}
\usepackage{cite}
\usepackage{tikz}
\usepackage{placeins}
\usepackage{orcidlink} 
\hypersetup{hidelinks}
\usetikzlibrary{arrows.meta}
\usepackage[colorlinks=true,linkcolor=blue!50!black,urlcolor=blue!50!black,citecolor=blue!50!black]{hyperref}

\usepackage{fontawesome5}
\makeatletter
\def\ps@firstpage{%
  \def\@oddhead{\hfill CQUeST-2026-0806}%
  \let\@evenhead\@oddhead
  \def\@oddfoot{}\def\@evenfoot{}}
\makeatother

\newcommand{\mphi}{m_\phi}
\newcommand{\mchi}{m_\chi}
\newcommand{\cp}{c^p}
\newcommand{\cn}{c^n}

\newcommand{\GeV}{\,\mathrm{GeV}}
\newcommand{\MeV}{\,\mathrm{MeV}}

\title{\textbf{Solar Capture versus Direct Detection\\ with a Light Mediator}}

\author{Gaurav Tomar\,\orcidlink{0000-0002-3468-5306}\\[2pt]
\small Center for Quantum Spacetime, Sogang University, \\ \small 35 Baekbeom-ro, Mapo-gu, Seoul, 121-742, South Korea}
\date{}

\begin{document}
\maketitle

\thispagestyle{firstpage}

\begin{abstract}
We study the impact of a light mediator on dark matter--nucleon scattering within the non-relativistic effective field theory framework, and show that its effects on direct detection and solar capture can differ substantially. The mediator propagator is incorporated in both, and we combine the LZ and PICO-60 results with the IceCube limit on solar dark matter annihilation. In the contact interaction limit, for spin-independent operators, LZ provides the strongest constraints for all but the lightest dark matter masses, where PICO-60 dominates. However, a mediator with a mass below a few tens of MeV weakens the strongest limit by up to several orders of magnitude relative to the contact case. The LZ limits are relaxed more than the IceCube ones, since solar capture typically probes lower momentum transfers than xenon detectors. As a result, IceCube provides the strongest constraints on isospin-violating couplings  over a range of dark matter masses above $20$ GeV, even for spin-independent interactions. We present the regions in the $(m_\chi,m_\phi)$ plane of dark matter and mediator masses, where each experiment provides the strongest constraint for each operator considered, along with the combined limits. A numerical tool for determining the strongest limits, including the associated matrix data, is publicly available at \href{https://github.com/tomarphysics/solar-dd-light-mediator}{\faGithub}.
\end{abstract}

\section{Introduction}

Weakly interacting massive particles (WIMPs) are among the most popular candidates for dark matter (DM) and are searched for through their scattering off nuclei (see for instance,~\cite{DD_Schumann2019,Billard:2021uyg}). Direct detection (DD) experiments provide the strongest limits on WIMP masses in the GeV--TeV range by looking for the recoil of a target nucleus, coming from liquid-xenon detectors such as LZ~\cite{LZ:2024zvo} and bubble chambers such as PICO-60~\cite{pico60_2019}. Neutrino telescopes provide a complementary probe. A WIMP can lose energy through scattering off nuclei in the Sun and become gravitationally captured~\cite{Gould:1987ir}. After thermalization, it can annihilate, producing neutrinos, and IceCube has set limits on the resulting annihilation rate~\cite{IceCube:2016dgk,IceCube:2025fcu}. Since the capture rate is determined by the same scattering amplitude that governs DD, the two types of experiments probe the same underlying interaction, but at different momentum transfers and for different nuclear targets.

The comparison between solar capture and DD is usually performed assuming a contact interaction, in which the mediator is much heavier than the momentum transfer $q$~\cite{Gao:2011bq,Yaguna:2016bga,Liang:2013dsa,Catena:2015iea,AvisKozar:2023iyb,Hooper:2025ohk,Nguyen:2026pdr} or for long-range interactions, where the propagator scales as $1/q^2$~\cite{Kang:2022bxr,Kumar:2012uh}. However, in general, the interaction can be mediated by a particle of finite mass $m_\phi$, such as a dark photon or a scalar~\cite{Essig:2013lka,An:2013xka}, and the squared amplitude is multiplied by the propagator factor $m_\phi^4/(q^2+m_\phi^2)^2$, which leads to the suppression of the rate for $q \gtrsim m_\phi$. Therefore, the contact limit is valid only when $m_\phi$ is larger than the largest momentum transfer relevant to the process. This condition is not satisfied automatically because different experiments probe different ranges of $q$. Light mediators have been studied in DD, where they modify the recoil spectrum~\cite{Guo:2013ypa, DelNobile:2015uua,Kahlhoefer:2017ddj}, and have been invoked to reconcile the results of different DD experiments~\cite{Chang:2009yt,Foot:2011pi,Foot:2012rk,Schwetz:2011xm,Fornengo:2011sz,Cotta:2013jna,Li:2014vza}.

The relative suppression of DD and solar capture is not fixed for a finite-mass mediator.  It depends on the momentum transfer and nuclear targets relevant to each experiment. The momentum transfer in xenon recoils ranges from $q\sim$ 22 to 135 MeV, corresponding to the region of interest in LZ. Solar capture probes a different range of $q$, determined by the nuclear composition of the Sun and the kinematics of WIMP scattering. Therefore, for $m_\phi$ in the MeV range, the constraint from IceCube relative to LZ can differ substantially from the contact case. Which experiment gives the strongest constraint depends on the DM mass, the DM coupling to nucleons, and $m_\phi$.

This dependence can be studied systematically in the non-relativistic effective field theory (NREFT) framework of WIMP-nucleon scattering~\cite{haxton1,haxton2}, in which a set of operators describes the interaction. Interference between different operators in DD was studied in global analyses of the NREFT couplings~\cite{Catena_Gondolo_global_fits,Catena_Gondolo_global_limits}. A semi-analytic method to derive constraints on the couplings in this framework, accounting for interference among operators as well as between proton and neutron couplings (isospin violation) was developed in~\cite{Brenner:2020mbp}. This method was later generalized to combine DD experiments (XENON1T and PICO-60) with IceCube~\cite{Brenner:2022qku}. For spin-independent (SI) scattering, isospin violation is known to modify the relative sensitivities of DD experiments and neutrino telescopes~\cite{Gao:2011bq,Yaguna:2016bga}.

The effect of the mediator mass on DD and on solar capture has been studied for momentum- and velocity-dependent interactions~\cite{Guo:2013ypa}. In DD, the interplay between a light mediator and the interference between proton and neutron couplings has been studied for SI scattering~\cite{Kahlhoefer:2017ddj}, while studies combining light mediators with solar capture have considered only a fixed ratio of proton and neutron couplings~\cite{Robertson:2017hdw,Chen:2015bwa}. An analysis covering general NREFT operators with independent proton and neutron couplings, including the interference between them, for a finite-mass mediator is therefore still missing. The interference determines, for each experiment, the directions in coupling space where it is least sensitive, for example through proton--neutron cancellations in xenon~\cite{feng_isospin_dm_2011}. At the same time, the mediator suppression, which depends on $q$, changes the relative strength of DD and solar capture. A limit on one coupling in the presence of interference therefore depends on how the mediator reweights the experiments, and neither the contact analysis with interference nor an analysis with a fixed ratio of proton and neutron couplings can show this.

In this work, we extend the analysis of Ref.~\cite{Brenner:2022qku} to a finite-mass mediator, using results from LZ, IceCube, and PICO-60. For each NREFT operator (Table~\ref{tab:nreft_ops}), taken one at a time, we compute the solar capture and DD rates with WimPyC~\cite{wimpyc} and WimPyDD~\cite{wimpydd}, modified to include the mediator propagator. Using the method of Ref.~\cite{Brenner:2022qku}, we derive limits on the couplings, including proton--neutron interference, in the plane of DM mass $m_\chi$ and mediator mass $m_\phi$, and determine which experiment gives the strongest limit. We also check how the interference between operators further weakens these limits (Table~\ref{tab:allop_interf}). Considering mediator masses of a few tens of MeV or smaller, IceCube can give stronger limits in regions where LZ dominates in the contact limit, including SI operators when the proton and neutron couplings differ. This depends on the operator, the relative size of the proton and neutron couplings, $m_\chi$ and $m_\phi$. The capture and DD rate matrices, along with a routine to obtain the limits, including proton--neutron interference, are publicly available on GitHub~\href{https://github.com/tomarphysics/solar-dd-light-mediator}{\faGithub}.\footnote{\url{https://github.com/tomarphysics/solar-dd-light-mediator}}.

The paper is organized as follows. Section~\ref{sec:framework} describes the NREFT framework and the mediator inclusion for DD and capture analyses, including a description of the capture rate in the Sun and the IceCube limits. Our analysis, using the combined $\chi^2$ method, is presented in Section~\ref{sec:analysis}, and we conclude in Section~\ref{sec:conclusions}. Appendix~\ref{app:expinput} describes the experimental inputs and the dependence on the annihilation channel, while Appendices~\ref{app:limits} and~\ref{app:remaining} give the results for the remaining operators.
\section{Framework}
\label{sec:framework}
In this section, we present the DD and solar capture rates for a finite-mass mediator, introduce the NREFT couplings and operators considered in our analysis, and describe the experimental constraints that we combine.
\subsection{Direct detection and capture rates with a finite-mass mediator}
\label{subsec:rates}
Both the capture of DM in the Sun and its detection in DD experiments are governed by the same DM--nucleus scattering process. The differential scattering rate corresponding to the recoil energy $E_R$ is given by,
\begin{align}
\frac{d R}{d E_R}=\sum_T N_T \int_{v_{\rm min}} d^3 v_T\,\frac{\rho_{\chi}}{m_{\chi}}\,f(\vec{v}_T)\,v_T\,\frac{d\sigma_T}{d E_R},
\label{eq:dr_der_ER_vT}
\end{align}
where $N_T$ denotes the number of nuclear targets of species $T$, $v_T\equiv|\vec{v_T}|$ is DM speed in the rest frame of the target nucleus, while
\begin{equation}
v_{\rm min}=\sqrt{\frac{m_T E_R}{2\mu_{\chi T}^2}},
\end{equation}
where $m_T$ is the target mass and $\mu_{\chi T}$ is the reduced mass of the DM particle and target nucleus $T$. 

In the single-scattering approximation, the rate at which DM particles are captured by the Sun reads~\cite{Gould:1987ir},
\begin{equation}
 C_\odot=\sum_T\int_0^{R_\odot}\!dr\,4\pi r^2\,\eta_T(r) \frac{\rho_\chi}{m_\chi}\int_{v\leq v_{{\rm max},T(r)}} d^3v\,\frac{f(\vec{v})}{v}\,w^2(r)
 \int_{\frac12 m_\chi v^2}^{\,2\mu_{\chi T}^2w(r)^2/m_T}\!dE_R\,\frac{d\sigma_T}{dE_R},
 \label{eq:crate}
\end{equation}
where $\eta_T(r)$ is the number density of the target species $T$ at a distance $r$ from the center of the Sun, for which we
adopt the Standard Solar Model AGSS09ph~\cite{Serenelli:2009yc}. In the above equation $v$ is the asymptotic speed of the incoming DM far from
the Sun, $w(r)^2=v^2+v^2_{\rm esc}(r)$ is the square of the DM speed at the distance $r$, with $v_{\rm esc}(r)$ denoting the escape speed there, and
$v_{\max,T}(r)=2\,v_{\rm esc}(r)\sqrt{m_\chi m_T}/|m_\chi-m_T|$ is the largest asymptotic speed for which capture is kinematically possible.

We take $\rho_\chi$ to be the local DM density and $f$ to be the DM velocity distribution, adopting the Standard Halo Model, a Maxwell-Boltzmann distribution with most probable speed $v_0=220$~km/s~\cite{v0_koposov}, truncated at the Galactic escape speed of 550~km/s~\cite{vesc_2014}, with $\rho_\chi=0.3$~GeV/cm$^3$~\cite{Read:2014qva}. 
In Eq.~\ref{eq:dr_der_ER_vT} and Eq.~\ref{eq:crate}, the differential cross section reads,
\begin{equation}
    \frac{d\sigma_T}{dE_R}=\frac{2m_T}{4\pi v^2_T}\left[\frac{1}{2j_\chi+1}\frac{1}{2j_T+1} \sum_{\rm spins}|\mathcal{M}_T|^2\right],
    \label{eq:diff_cs}
\end{equation}
where, assuming that the nuclear interaction is the sum of the interactions of the DM with the
individual nucleons in the nucleus, each described by the Hamiltonian,
\begin{equation}
 \mathcal{H}(\mathbf{r})=\sum_{\tau=0,1}\sum_{i} c_i^{\tau}\,\mathcal{O}_i(\mathbf{r})\,t^{\tau},
 \label{eq:H}
\end{equation}
we write,
\begin{equation}
  \frac{1}{2 j_{\chi}+1} \frac{1}{2 j_{T}+1}\sum_{\rm spins}|\mathcal{M}_T|^2=
  \frac{4\pi}{2 j_{T}+1} \sum_{\tau=0,1}\sum_{\tau^{\prime}=0,1}\sum_{k} R_k^{\tau\tau^{\prime}} W_{T k}^{\tau\tau^{\prime}}(y).
\label{eq:squared_amplitude}
\end{equation}
Here $\mathcal{O}_i$, $i=1,3,4,\dots,15$, are the operators described in Table~\ref{tab:nreft_ops}, $t^0$ and $t^1$ are the isospin matrices acting on the nucleon, and $c_i^{\tau}$ are the couplings in Eq.~\ref{eq:H}, with $c_i^{0,1}=c_i^p\pm c_i^n$. In Eq.~\ref{eq:squared_amplitude}, $j_{\chi}$ and $j_{T}$ are the DM
and the target nucleus spins, respectively, while the
$R_k^{\tau\tau^{\prime}}$ are DM response functions
which depend on the couplings $c^{\tau}_i$ as well as the transferred
momentum $\vec{q}$ and the velocity $\vec{v}^{\perp}$ (Table~\ref{tab:nreft_ops}), and the $W^{\tau\tau^{\prime}}_{T k}(y)$
are nuclear response functions, with $k$=$M$, $\Phi^{\prime\prime}$,
$\Phi^{\prime\prime}M$, $\tilde{\Phi}^{\prime}$,
$\Sigma^{\prime\prime}$, $\Sigma^{\prime}$, $\Delta$, $\Delta\Sigma^{\prime}$, following the notation in
\cite{haxton1,haxton2}. The $W^{\tau\tau^{\prime}}_{T
  k}(y)$ are functions of $y\equiv (qb/2)^2$, where $b$ is the size
of the nucleus. For the target nuclei $T$ the functions $W^{\tau\tau^{\prime}}_{T k}(y)$,
calculated using nuclear shell models, have been provided in
Refs.~\cite{haxton2,catena} under the assumption that the DM
particle couples to the nucleus through local one--body interactions with the nucleons.

We consider the exchange of a single mediator \(\phi\) that couples to protons and neutrons through the same operator \(\mathcal{O}_i\) of Table~\ref{tab:nreft_ops}, with couplings $c^N_i$ ($N=p,n$). Relative to the contact-interaction case, the mediator propagator introduces a momentum-dependent factor in the scattering amplitude. Consequently, the squared amplitude in Eq.~\ref{eq:squared_amplitude} is multiplied by,
\begin{equation}
 \mathcal{P}_\phi(q)=\frac{m_\phi^4}{(q^2+m_\phi^2)^2},
 \label{eq:mprop}
\end{equation}
where $\mathcal P_\phi\to1$ for $m_\phi\to\infty$ (contact limit, which reproduces the standard NREFT result), and $q^2=2m_TE_R$ for both DD and capture. The couplings $c_i^{N}$ are defined at $q=0$, i.e.\ they are the effective contact couplings. The exchange is spacelike, so the mediator is never produced on shell. We do not include DM self-interactions generated by $\phi$, nor independent bounds on $\phi$ (e.g.\ from stellar cooling, beam dumps, or BBN)~\cite{Essig:2013lka}, which depend on the UV completion.
For $q\gg m_\phi$ the rate at fixed $c_i^{N}$ is suppressed by $m_\phi^4/q^4$ relative to the contact case.

\begin{table}[t]
\centering
\renewcommand{\arraystretch}{1.15}
\setlength{\tabcolsep}{4pt}
\begin{tabular}{r@{\;=\;}l@{\hspace{1cm}}r@{\;=\;}l}
\hline
$\mathcal{O}_1$    & $1_\chi 1_N$ &
$\mathcal{O}_9$    & $i\,\vec{S}_\chi\cdot\big(\vec{S}_N\times\tfrac{\vec{q}}{m_N}\big)$ \\
$\mathcal{O}_3$    & $i\,\vec{S}_N\cdot\big(\tfrac{\vec{q}}{m_N}\times\vec{v}^{\perp}\big)$ &
$\mathcal{O}_{10}$ & $i\,\vec{S}_N\cdot\tfrac{\vec{q}}{m_N}$ \\
$\mathcal{O}_4$    & $\vec{S}_\chi\cdot\vec{S}_N$ &
$\mathcal{O}_{11}$ & $i\,\vec{S}_\chi\cdot\tfrac{\vec{q}}{m_N}$ \\
$\mathcal{O}_5$    & $i\,\vec{S}_\chi\cdot\big(\tfrac{\vec{q}}{m_N}\times\vec{v}^{\perp}\big)$ &
$\mathcal{O}_{12}$ & $\vec{S}_\chi\cdot(\vec{S}_N\times\vec{v}^{\perp})$ \\
$\mathcal{O}_6$    & $\big(\vec{S}_\chi\cdot\tfrac{\vec{q}}{m_N}\big)\big(\vec{S}_N\cdot\tfrac{\vec{q}}{m_N}\big)$ &
$\mathcal{O}_{13}$ & $i\,(\vec{S}_\chi\cdot\vec{v}^{\perp})\big(\vec{S}_N\cdot\tfrac{\vec{q}}{m_N}\big)$ \\
$\mathcal{O}_7$    & $\vec{S}_N\cdot\vec{v}^{\perp}$ &
$\mathcal{O}_{14}$ & $i\,\big(\vec{S}_\chi\cdot\tfrac{\vec{q}}{m_N}\big)(\vec{S}_N\cdot\vec{v}^{\perp})$ \\
$\mathcal{O}_8$    & $\vec{S}_\chi\cdot\vec{v}^{\perp}$ &
$\mathcal{O}_{15}$ & $-\big(\vec{S}_\chi\cdot\tfrac{\vec{q}}{m_N}\big)\big[(\vec{S}_N\times\vec{v}^{\perp})\cdot\tfrac{\vec{q}}{m_N}\big]$ \\
\hline
\end{tabular}
\caption{The NREFT operators for spin-1/2 DM. Here $\vec{S}_\chi$ and $\vec{S}_N$ are the DM and nucleon spins, $m_N$ is the nucleon mass, and $\vec{v}^{\perp}=\vec{v}+\vec{q}/2\mu_N$, where $\vec{v}$ is the DM--nucleon relative velocity and $\mu_N$ is the DM--nucleon reduced mass.}
\label{tab:nreft_ops}
\end{table}
\subsection{Rates as quadratic forms}
For both DD and solar capture rates, the signal in each experiment $\mathcal{E}$ is a quadratic form in the couplings,
\begin{equation}
 N^{\rm sig}_\mathcal{E}(\bm c)=\bm c^{T}\mathbb{N}_\mathcal{E}\,\bm c,
 \label{eq:nsig}
\end{equation}
where $\bm c=(c^p_1,\,c^n_1,\,c^p_3,\,c^n_3,\,\dots,\,c^p_{15},\,c^n_{15})^{T}$ has
components $c_\alpha$, $\alpha=1,\dots,28$, collecting the proton and neutron
couplings of the NREFT operators $\mathcal{O}_i$. $\mathbb{N}_\mathcal{E}$ is a $28\times28$ symmetric matrix that depends on $m_\chi$ and $m_\phi$. For DD it contains the nuclear response functions folded with the halo and the detector details, and for capture it contains the response functions folded with the solar composition and the capture kinematics. We modified WimPyDD~\cite{wimpydd} and its extension
WimPyC~\cite{wimpyc} to accommodate the propagator $\mathcal{P}_\phi(q)$
(Eq.~\ref{eq:mprop}) and used them to compute $\mathbb{N}_{\mathcal{E}}$ for the DD rate (Eq.~\ref{eq:dr_der_ER_vT}) and the solar capture rate (Eq.~\ref{eq:crate}). In our analysis, we consider the DD results from LZ~\cite{LZ:2024zvo} and PICO-60~\cite{pico60_2019}, and the solar capture limits of IceCube~\cite{IceCube:2025fcu}. The implementation of each experiment is described in Appendix~\ref{app:expinput}.
\subsection{Experimental $\chi^2$}
\label{subsec:chi2}
The $\chi^2$ of each experiment $\mathcal{E}$ is defined from its likelihood~\cite{Liu:2017kmx},
\begin{equation}
    \chi^2_{\mathcal{E}}(\bm c)= -2\ln\mathcal{L}\big(N^{\rm sig}_{\mathcal{E}}(\bm c)\big),
\end{equation}
where the likelihood depends on the number of signal events $N^{\rm sig}_{\mathcal{E}}$, the expected background $N^{\rm bck}_{\mathcal{E}}$ and the observed events $N^{\rm obs}_{\mathcal{E}}$ (for LZ and PICO-60). Since $\chi^2_\mathcal{E}$ is a smooth function of $N^{\rm sig}_\mathcal{E}$, it is well approximated by a quadratic polynomial,
\begin{equation}
 \chi^2_\mathcal{E}(N^{\rm sig}_\mathcal{E})=A_\mathcal{E}+B_\mathcal{E}N^{\rm sig}_\mathcal{E}+C_\mathcal{E}\,(N^{\rm sig}_\mathcal{E})^2 ,
\end{equation}
where the coefficients $A_\mathcal{E}$, $B_\mathcal{E}$ and $C_\mathcal{E}$ for the considered experiments are listed in Table~\ref{tab:chi2_coeffs}. For IceCube, the signal is proportional to the annihilation rate $\Gamma_{\rm ann}$. As in the IceCube analysis~\cite{IceCube:2025fcu}, we assume equilibrium between capture and annihilation, so that $\Gamma_{\rm ann}=C_\odot/2$, and we use $N^{\rm sig}_{\rm IceCube}=C_\odot$, absorbing the proportionality constant in the coefficient $C_{\rm IceCube}$. IceCube does not publish the limit on $\Gamma_{\rm ann}$ directly, so we estimate it from the 90\% C.L. spin-dependent (SD) exclusion curve for the $\tau^+\tau^-$ channel, interpolated in $m_\chi$, obtaining $C_\odot\le 2\Gamma_{\rm ann}^{\rm lim}$. We assume a Gaussian likelihood, as expected in the large-background limit, with its width fixed by the published limit. This gives the IceCube coefficients in Table~\ref{tab:chi2_coeffs} for the $\tau^+\tau^-$ channel and reproduces the published SD limit. The same procedure applies to the $W^+W^-$ and $b\bar b$ channels, and the dependence of the limits on the annihilation channel is discussed in Appendix~\ref{app:expinput}.

The $90\%$ C.L. allowed region for the coupling strengths of a single experiment $\mathcal{E}$ is determined by the condition,
\begin{equation}
 \chi^2_{\mathcal{E}}-\chi^2_{\mathcal{E},\rm min}=2.71 ,
\end{equation}
where $\chi^2_{\mathcal{E},\rm min}$ is obtained by minimizing $\chi^2_{\mathcal{E}}$ over the number of signal events\footnote{For PICO-60 second bin, which has zero observed events, the 90\% C.L. corresponds to $\chi^2=4.6$, in combinations with other experiments the criterion $\chi^2-\chi^2_{\rm min}=2.71$ is used.}. Since $\chi^2_{\mathcal{E}}$ depends on the couplings only through $N^{\rm sig}_{\mathcal{E}}$, this condition fixes the largest allowed number of signal events, $N^{\rm sig}_{\mathcal{E}}(\bm c^{\max})$. The method of~\cite{Brenner:2022qku} then gives the maximum value of the coupling $c_\alpha$,
\begin{equation}
    c^{\rm max}_\alpha=\sqrt{N^{\rm sig}_{\mathcal{E}}(\bm c^{\rm max})\,(\mathbb{N}^{-1}_{\mathcal{E}})_{\alpha\alpha}},
    \label{eq:cmax}
\end{equation}
where, for a single operator $\mathcal{O}_i$, $\mathbb{N}_{\mathcal{E}}$ is restricted to the $2\times2$ block of $(c_i^p,c_i^n)$. The same method applies to combinations of experiments,  by replacing $\chi^2_{\mathcal{E}}$ with $\chi^2=\sum_{\mathcal{E}}\chi^2_{\mathcal{E}}$.
\begin{table}[t]
\centering
\renewcommand{\arraystretch}{1.2}
\begin{tabular}{lccc}
\hline
Experiment & $A_\mathcal{E}$ & $B_\mathcal{E}$ & $C_\mathcal{E}$ \\
\hline
PICO-60 (bin 1)  & 5.44 & $-1.728$ & 0.2901 \\
PICO-60 (bin 2)  & 0    & 2        & 0 \\
LZ           & 0    & 1.464    & 0 \\
IceCube     & 0    & 0        & $\Delta/(2\,\Gamma_{\rm ann})^2$  \\
\hline
\end{tabular}
\caption{Coefficients of the quadratic $\chi^2_\mathcal{E}$ for each experiment, with $\Delta=2.71$. For IceCube, $\Gamma_{\rm ann}(m_\chi)$ is the 90\% C.L. limit on the annihilation rate for $\tau^+\tau^-$ (Appendix~\ref{app:expinput}).}
\label{tab:chi2_coeffs}
\end{table}
\begin{figure}[t!]
\centering
\includegraphics[width=\textwidth]{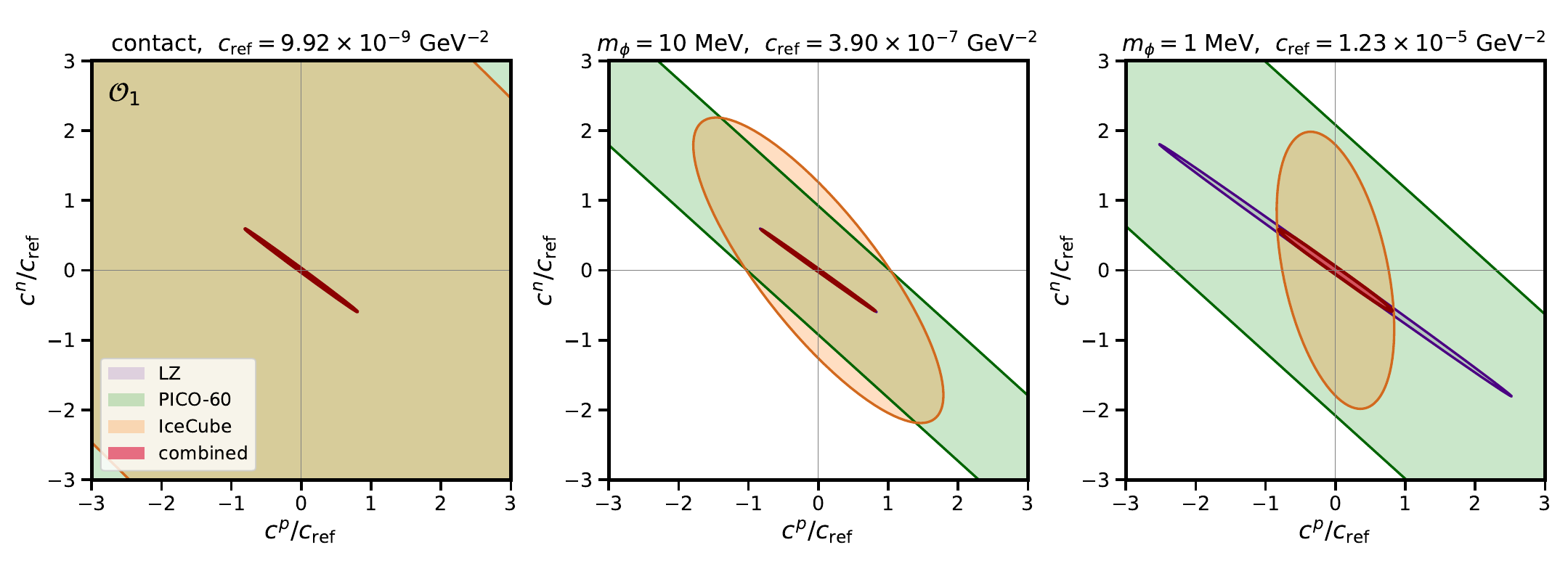}
\includegraphics[width=\textwidth]{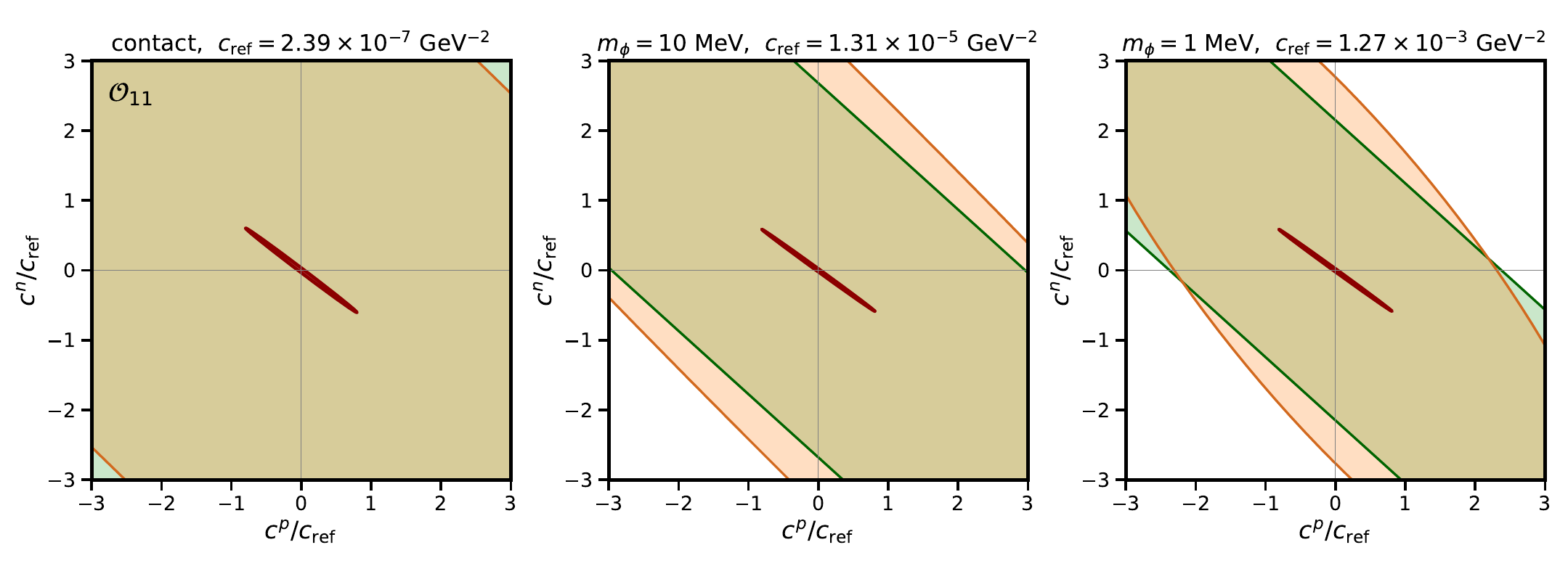}
\caption{The 90\% C.L. allowed regions for the $\mathcal{O}_1$ and $\mathcal{O}_{11}$ operators in the $(\cp,\cn)$ plane, showing the results for LZ (purple), PICO-60 (green), and IceCube (orange), along with their combination (red). In each panel the couplings are normalized to $c_{\rm ref}$, the largest extent of the combined region from the origin. All regions are computed for $\mchi=100~\GeV$ and three mediator masses: $m_\phi\to\infty$ (contact interaction), $m_\phi=10$ MeV, and $m_\phi=1$ MeV.}
\label{fig:si_ellipses}
\end{figure}
\begin{figure}[t!]
\centering
\includegraphics[width=\textwidth]{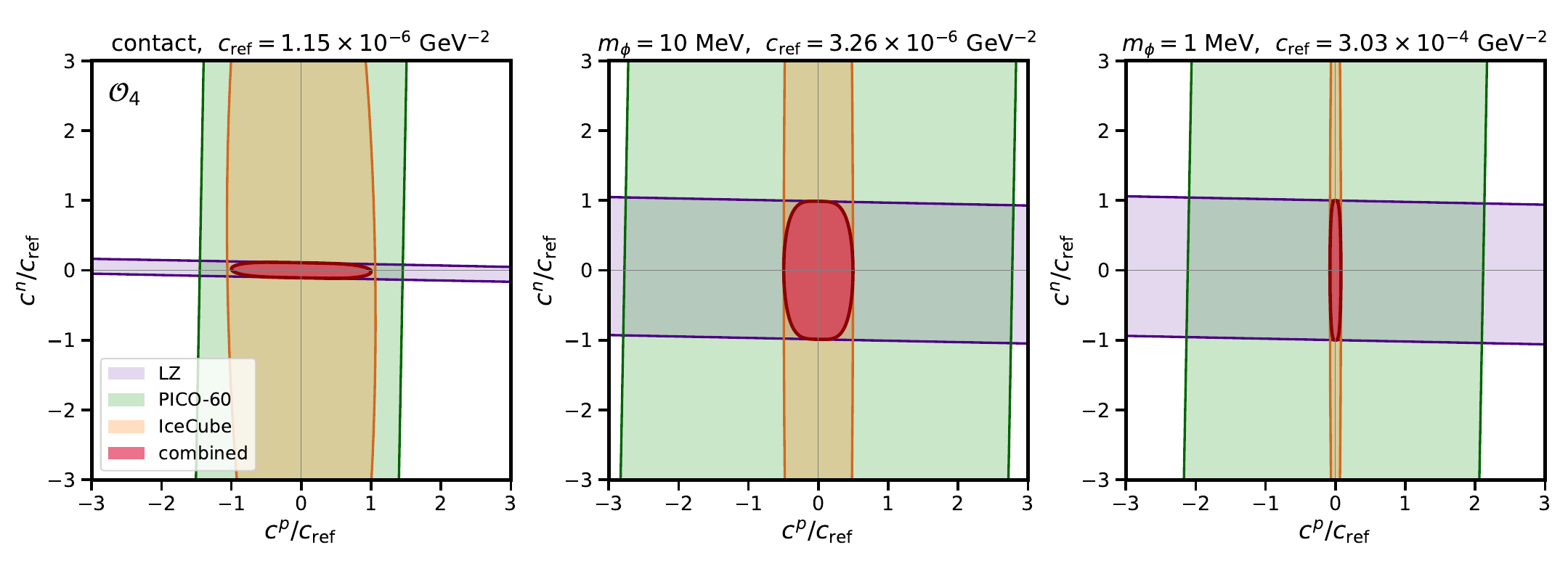}
\includegraphics[width=\textwidth]{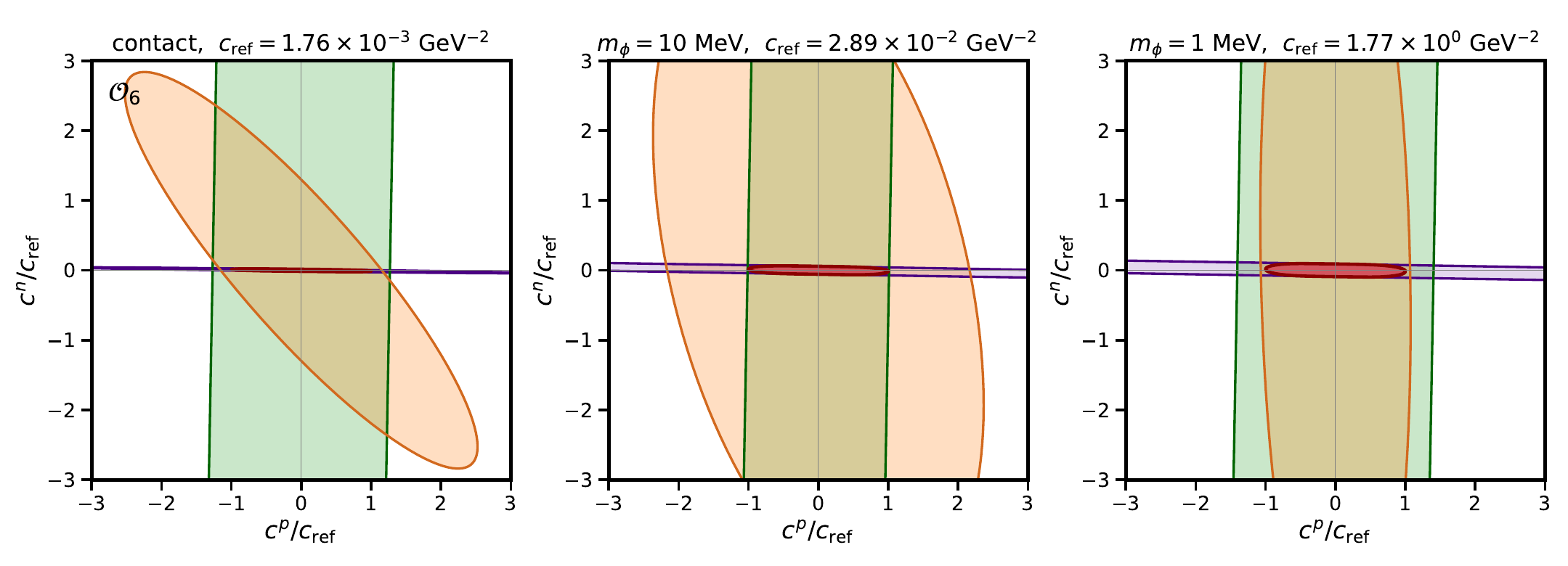}
\caption{Same as Fig.~\ref{fig:si_ellipses}, but for the SD operators $\mathcal{O}_4$ and $\mathcal{O}_6$.}
\label{fig:sd_ellipses}
\end{figure}
\section{Analysis}
\label{sec:analysis}
We compute $\mathbb{N}_{\mathcal{E}}$ on a grid of DM masses between $m_\chi=3$~GeV and 10~TeV, and mediator masses between $m_\phi=0.1$~MeV and 1~GeV, including the contact limit $m_\phi\to\infty$. The limits are calculated for all NREFT operators. However, we show $\mathcal{O}_1$, $\mathcal{O}_{11}$, $\mathcal{O}_4$ and $\mathcal{O}_6$ as representative cases of momentum-independent ($\mathcal{O}_1$, $\mathcal{O}_4$) and momentum-dependent ($\mathcal{O}_{11}$, $\mathcal{O}_6$) operators. Based on the sharing of nuclear response functions, we group $\mathcal{O}_1$ and $\mathcal{O}_{11}$ ($M$) and $\mathcal{O}_4$ and $\mathcal{O}_6$ ($\Sigma',\Sigma''$) in the figures, while each operator is analyzed separately.

For each operator, we derive the upper limits on the proton and neutron couplings, $c_i^p$ and $c_i^n$, and on the isoscalar coupling $c_i^{\rm iso}\equiv c_i^p=c_i^n$, from each experiment and from their combination, following the method described in Section~\ref{subsec:chi2}. We include the interference between $c^p_i$ and $c^n_i$, where the limit on one coupling is obtained by optimizing over the value of the other. In the figures showing the limits as a function of $m_\chi$ and $m_\phi$ and in the tables, $c_i^{\rm iso}$, $c_i^{p}$ and $c_i^{n}$ denote the corresponding upper limits $c^{\max}$ of Eq.~\ref{eq:cmax}, shown multiplied by $m^2_W$ (with $m_W$ the $W$ boson mass).

The IceCube limits are obtained assuming capture-annihilation equilibrium in the Sun, following the IceCube analysis~\cite{IceCube:2025fcu}. In equilibrium the annihilation rate does not depend on the annihilation cross section $\langle\sigma v\rangle$, so the IceCube constraint on $c^{\max}$ does not either. If equilibrium is not reached, the IceCube limits would be weaker. The limit is obtained by recasting the published 90\% C.L. limit for the $\tau^+\tau^-$ channel, as described in Appendix~\ref{app:expinput}. For the $b\bar b$ and $W^+W^-$ channels, the IceCube-only $c^{\max}$ scales with the square root of the ratio of the limits on $\Gamma_{\rm ann}$. The resulting dependence of the limits on the annihilation channel is shown in Appendix~\ref{app:expinput}. The capture rate is computed for single scattering, as in Section~\ref{subsec:rates}, and we restrict to $m_\chi\geq 20$~GeV, where evaporation can be neglected~\cite{Garani:2021feo}. The LZ and PICO-60 limits are used for $m_\chi\geq 9$~GeV and $m_\chi\geq 3$~GeV respectively (Appendix~\ref{app:expinput}).
\subsection{Allowed regions in the $c^p$--$c^n$ plane}
In Fig.~\ref{fig:si_ellipses}, we show the 90\% C.L. allowed regions in the $c^p$--$c^n$ parameter space for LZ, PICO-60 and IceCube experiments, considering SI operators $\mathcal{O}_1$ and $\mathcal{O}_{11}$ at $m_\chi=100$~GeV and three mediator masses: $m_\phi\to\infty$ (contact), $m_\phi=10$~MeV, and $m_\phi=1$~MeV. Since the signal is a quadratic form in the couplings (Eq.~\ref{eq:nsig}), each allowed region is an ellipse centered at the origin. The ellipses are strongly elongated along the direction in which the proton and neutron contributions interfere destructively, so a single experiment allows much larger couplings along that direction than the limit it gives when only one coupling is non-zero. The elongation direction differs between the experiments, since it depends on the target nuclei. Consequently, combining the experiments closes the allowed region, with the maximal couplings corresponding to the extreme points of the combined region.

A similar analysis for SD operators $\mathcal{O}_4$ and $\mathcal{O}_6$ is shown in Fig.~\ref{fig:sd_ellipses}, where the LZ and PICO-60 regions are elongated along directions close to the $c^n$ and $c^p$ axes, respectively. LZ is sensitive mainly to the neutron coupling, while PICO-60 is sensitive mainly to the proton coupling, and so is IceCube for $\mathcal{O}_4$. As the LZ and PICO-60 regions are almost aligned with the axes, the combination closes the region, and the impact of the interference is smaller than for SI operators.

The reduction of $m_\phi$ suppresses the signal at fixed couplings, so larger couplings are needed to reach the experimental limits, and the allowed region of each experiment grows, as shown by the increase of $c_{\rm ref}$ in the panel titles of Figs.~\ref{fig:si_ellipses}--\ref{fig:sd_ellipses}.
Since the mediator suppresses solar capture less than the DD rate (see the next subsection), the LZ region expands faster than the IceCube one as $m_\phi$ decreases. In the case of the SI operators, the IceCube region therefore shrinks and rotates relative to the combined region, while the LZ region keeps its orientation. For $\mathcal{O}_1$ at $m_\phi=1$~MeV the IceCube region cuts the LZ region, so that the combined limit is set by IceCube, whereas for $\mathcal{O}_{11}$ the IceCube region remains wider than the LZ one. For the SD operators, the IceCube limit on $c^p$ relaxes less than the LZ limit on $c^n$. For $\mathcal{O}_4$ the combined region is therefore elongated along $c^p$ in the contact limit and along $c^n$ at $m_\phi=1$~MeV, and for $\mathcal{O}_6$ the IceCube region rotates from a tilted ellipse to a nearly vertical one.
\begin{figure}[t!]
\centering
\includegraphics[width=\textwidth]{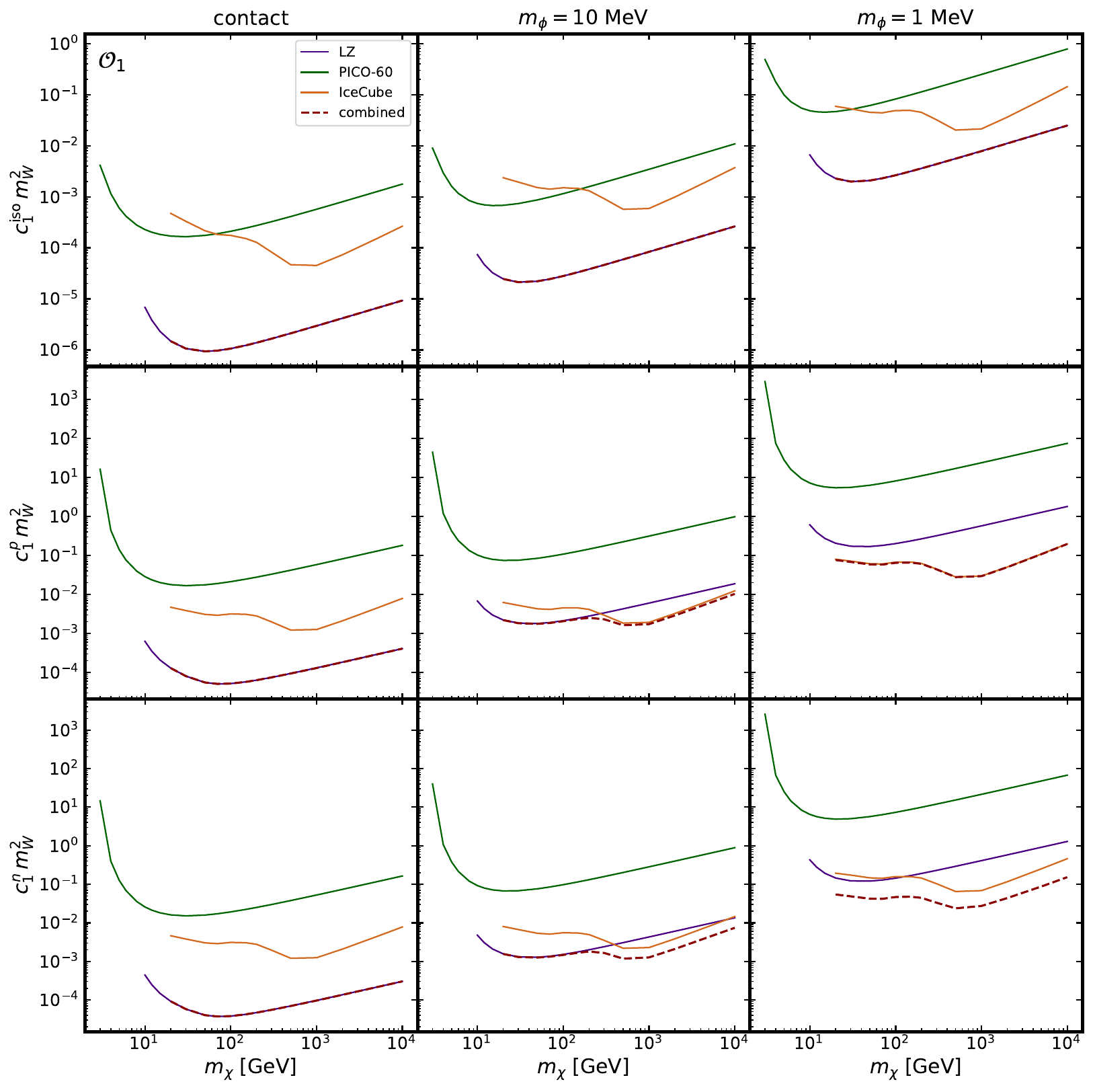}
\caption{The 90\% C.L. upper limits on the $\mathcal{O}_1$ coupling from LZ (purple), PICO-60 (green), IceCube (orange), and their combination (red). The rows show the isoscalar, proton and neutron couplings, and the columns show the contact interaction, $m_\phi=10$~MeV and $m_\phi=1$~MeV.}
\label{fig:cmax_op1}
\end{figure}
\begin{figure}[t!]
\centering
\includegraphics[width=\textwidth]{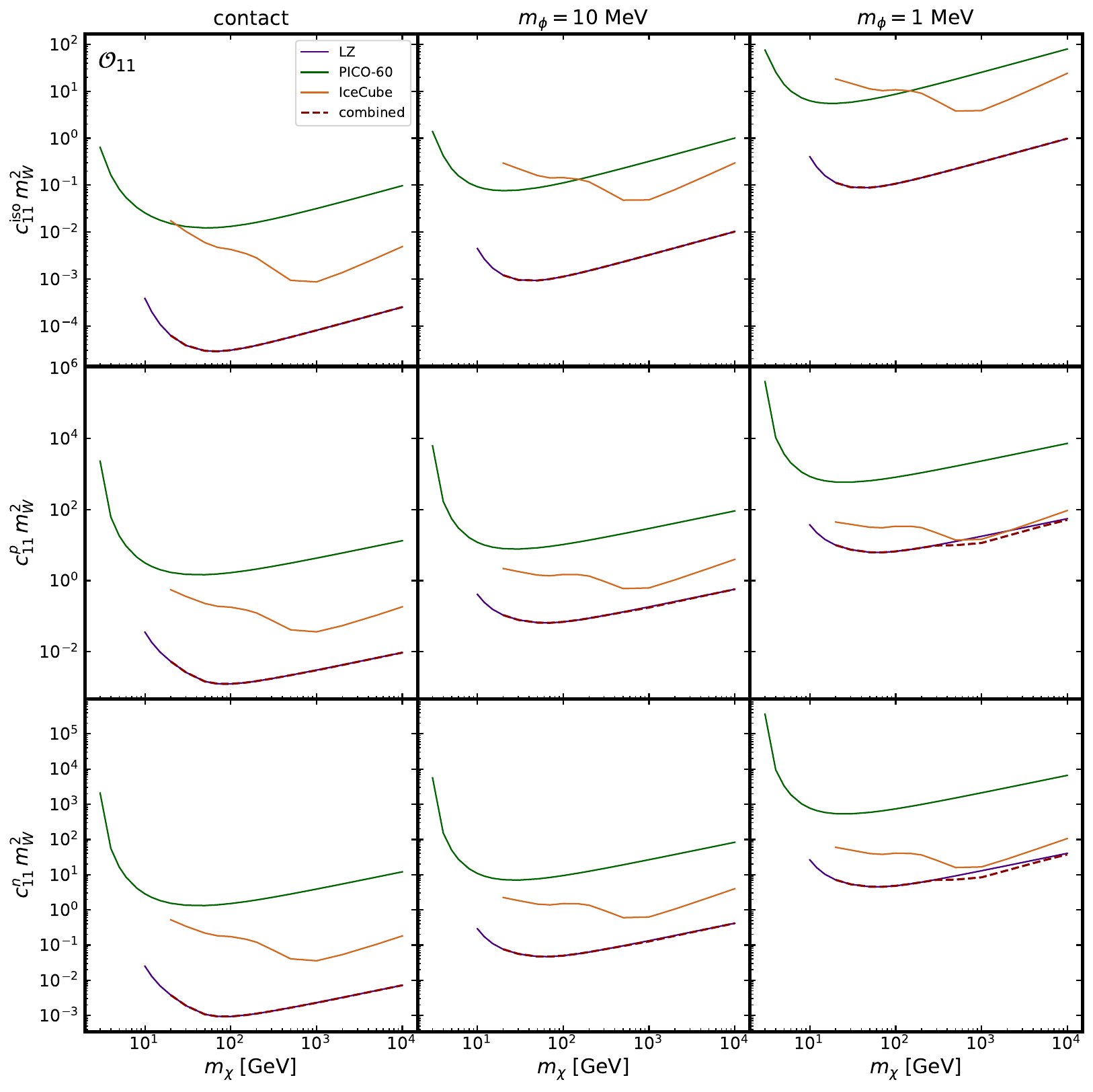}
\caption{Same as Fig.~\ref{fig:cmax_op1}, but for $\mathcal{O}_{11}$.}
\label{fig:cmax_op11}
\end{figure}
\begin{figure}[t!]
\centering
\includegraphics[width=\textwidth]{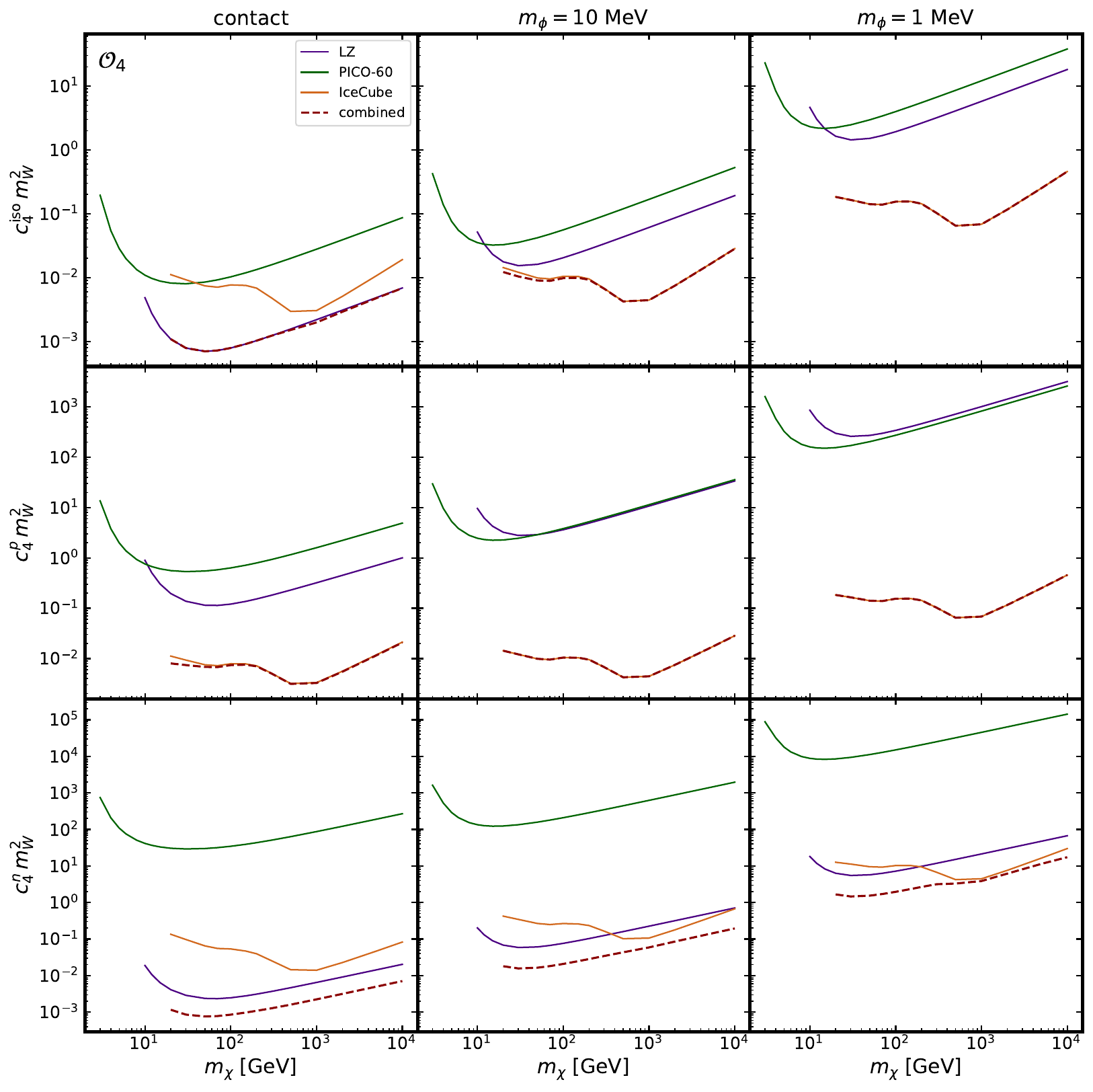}
\caption{Same as Fig.~\ref{fig:cmax_op1}, but for $\mathcal{O}_{4}$.}
\label{fig:cmax_op4}
\end{figure}

\begin{figure}[t!]
\centering
\includegraphics[width=\textwidth]{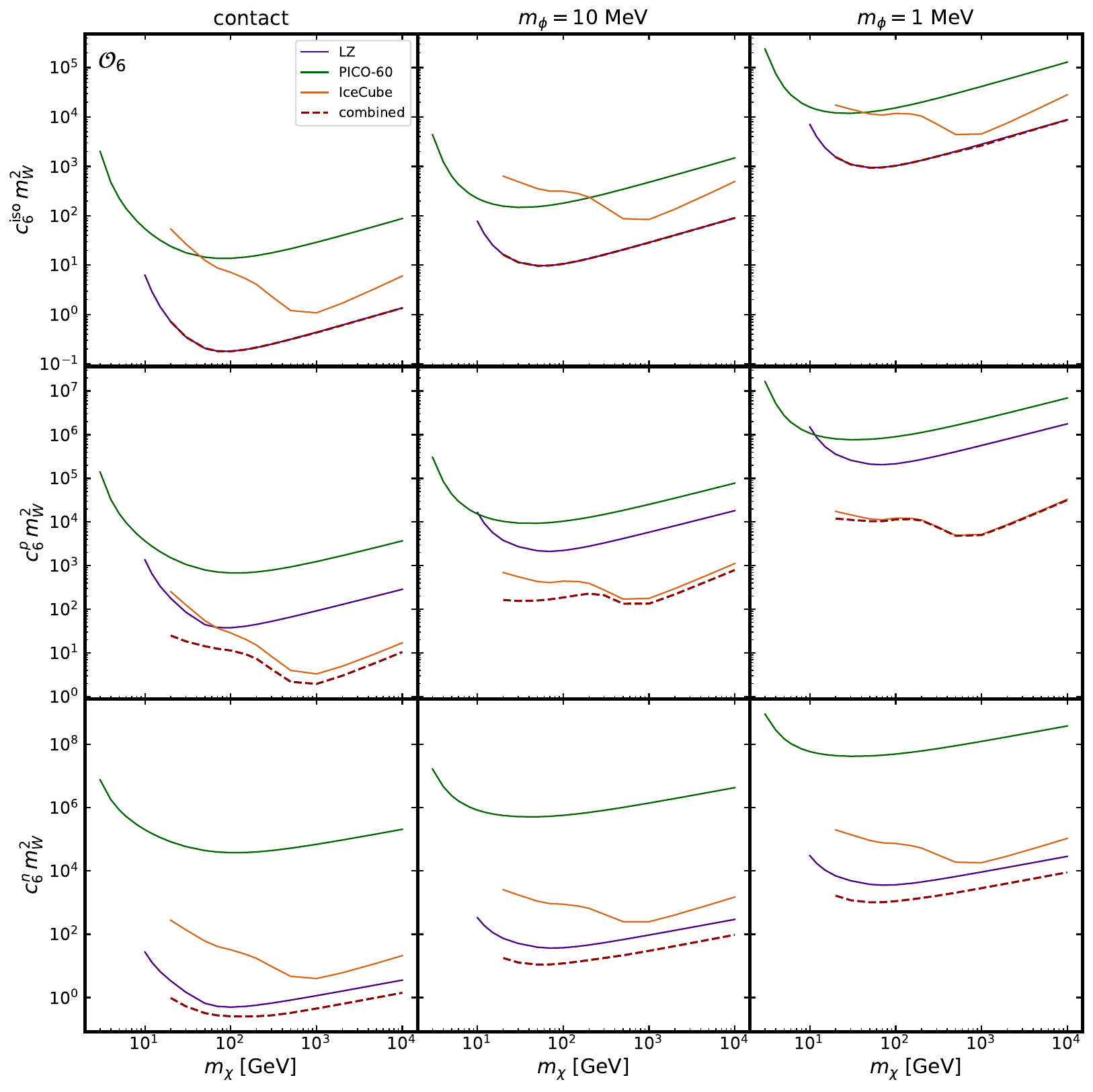}
\caption{Same as Fig.~\ref{fig:cmax_op1}, but for $\mathcal{O}_{6}$.}
\label{fig:cmax_op6}
\end{figure}
\subsection{Limits on single couplings}
The extreme values of $c^p$ and $c^n$ on the allowed regions of Figs.~\ref{fig:si_ellipses}--\ref{fig:sd_ellipses} are obtained with Eq.~\ref{eq:cmax} taking into account interference with the other coupling. We compare them with the limits for the isoscalar case. Figure~\ref{fig:cmax_op1} shows the upper limits on $c_1^{\rm iso}m^2_W$, $c_1^{p}m^2_W$ and $c_1^{n}m^2_W$, as a function of $m_\chi$ for LZ, PICO-60, IceCube and their combination. The same is shown in Fig.~\ref{fig:cmax_op11} for $\mathcal{O}_{11}$. As before, we consider the contact interaction (left), $m_\phi=10$~MeV (middle), and $m_\phi=1$~MeV (right). In the isoscalar case (top row), LZ provides the strongest limit for all DM masses above 9~GeV, below which PICO-60 dominates, for all the mediator masses considered, so the mediator does not change which experiment dominates, although it relaxes the best limit by a factor that grows with decreasing $m_\phi$ (Table~\ref{tab:relaxation}). For the proton and neutron couplings (middle and bottom rows) the situation is different. For the contact interaction LZ again dominates. For $\mathcal{O}_1$ and $m_\phi=10$~MeV, LZ gives the strongest limit at low masses, while IceCube takes over for $m_\chi\gtrsim 280$~GeV in the proton case and for $400~\mathrm{GeV}\lesssim m_\chi\lesssim 8$~TeV in the neutron case. For $\mathcal{O}_{11}$ and the same $m_\phi$, LZ remains the strongest over the whole mass range considered. Taking into account $m_\phi=1$~MeV for $\mathcal{O}_1$, IceCube provides the strongest limit for $m_\chi\gtrsim 20$~GeV in the proton case and for $m_\chi\gtrsim 130$~GeV in the neutron case. For $\mathcal{O}_{11}$ and $m_\phi=$1 MeV, IceCube contributes slightly to the combined limit on the proton and neutron couplings for $m_\chi\gtrsim 300$~GeV. Where the LZ and IceCube limits are comparable, the combination is stronger than both, since the LZ and IceCube regions have different orientations (Fig.~\ref{fig:si_ellipses}).

To understand why IceCube takes over from LZ in Figs.~\ref{fig:cmax_op1} and \ref{fig:cmax_op11}, we compare the two limits. For $\mathcal{O}_1$ and $\mathcal{O}_{11}$, the IceCube limit is weaker than the LZ limit for the contact interaction, by a factor of at least $9$ for isoscalar, proton and neutron couplings. For isoscalar couplings this remains true for all the mediator masses we consider, with a factor of at least $2$ for $\mathcal{O}_1$ and $10$ for $\mathcal{O}_{11}$. For proton and neutron couplings the ratio of the IceCube to the LZ limit decreases as $m_\phi$ decreases, which brings IceCube close to LZ and, for $\mathcal{O}_1$, below it. The main reason is the cancellation between the proton and neutron contributions. At $m_\chi = 100$ GeV and $m_\phi = 10$ MeV, this cancellation relaxes the xenon bound, relative to the limit with the other coupling set to zero, by a factor of $31$ ($\mathcal{O}_1$) or $26$ ($\mathcal{O}_{11}$), whereas, since the capture in the Sun is dominated by hydrogen and helium, it relaxes the IceCube bound by only $1.7$ ($\mathcal{O}_1$) or $5.2$ ($\mathcal{O}_{11}$). For $\mathcal{O}_1$, the mediator also relaxes the xenon bound more than the IceCube bound, even without interference, because it suppresses the solar capture less than the DD rate. The same holds for $m_\phi = 1$~MeV, where the difference between the two experiments is larger.

In Fig.~\ref{fig:cmax_op4} we show the maximal coupling $c_4$ for the SD operator $\mathcal{O}_4$. In the isoscalar case, LZ gives the strongest limit for the contact interaction, but IceCube gives the strongest limit wherever it is available for $m_\phi=10$ and 1~MeV, so for the SD interaction the mediator does change which experiment dominates. For the proton coupling IceCube gives the strongest limit for the three mediator masses, and it is stronger than LZ and PICO-60 by at least one order of magnitude for the contact interaction and by at least two orders of magnitude for $m_\phi=10$ and 1~MeV. For the neutron coupling, LZ gives the strongest limit for the contact interaction and, for $m_\phi=10$ (1)~MeV, for $m_\chi\lesssim 360$ (200)~GeV, while IceCube is the strongest above these masses. The combination is stronger than the best single experiment, by up to a factor of about $4$, since the LZ and IceCube regions are elongated along different directions (Fig.~\ref{fig:sd_ellipses}).

In contrast with $\mathcal{O}_4$, for $\mathcal{O}_6$ (Fig.~\ref{fig:cmax_op6}), LZ gives the strongest limit in the isoscalar case for the three mediator masses. For the proton coupling, IceCube gives the strongest limit for $m_\chi\gtrsim 70$~GeV for the contact interaction and for all masses for $m_\phi=10$ and 1~MeV, while for the neutron coupling LZ is the strongest, but the combination improves on it by up to a factor of about $4$, since the LZ and IceCube regions are elongated along different directions. For both SD operators, IceCube is more competitive for the proton coupling because the Sun is rich in hydrogen, whose spin is carried by a proton, while the xenon spin is carried mainly by the neutron, so the LZ limit on the proton coupling is much weaker. For the remaining operators, the combined limits at $m_\chi=100$~GeV are given in Table~\ref{tab:cmax} (Appendix~\ref{app:limits}), and the limits for all masses are provided in the data release.

We consider one operator at a time. Interference between operators can only weaken the limits on $c^p_i$ and $c^n_i$ compared to the limits of a single-operator. We checked this for the sets of operators listed in Table~\ref{tab:allop_interf}, at $m_\chi = 100$ GeV, using the contact interaction, $m_\phi = 10$ MeV and $m_\phi = 1$ MeV. The combined limit weakens by less than $25\%$ for $\mathcal{O}_4$, $\mathcal{O}_5$, $\mathcal{O}_6$, $\mathcal{O}_8$ and $\mathcal{O}_9$, and by up to a factor of about $10$ for sets involving $\mathcal{O}_1$, $\mathcal{O}_3$, $\mathcal{O}_{11}$, $\mathcal{O}_{12}$ and $\mathcal{O}_{15}$. The size of the effect depends on $m_\chi$ and $m_\phi$.
\begin{table}[t]
\centering
\begin{tabular}{llcc}
\hline
Operator & Coupling & $m_\phi=10$~MeV & $m_\phi=1$~MeV \\
\hline
$\mathcal{O}_{1}$  & isoscalar & 22.6 & $2.1\times10^{3}$ \\
$\mathcal{O}_{1}$  & proton    & 32.0 & $5.5\times10^{2}$ \\
$\mathcal{O}_{1}$  & neutron   & 31.6 & $6.4\times10^{2}$ \\
\hline
$\mathcal{O}_{11}$ & isoscalar & 32.3 & $3.1\times10^{3}$ \\
$\mathcal{O}_{11}$ & proton    & 52.5 & $5.1\times10^{3}$ \\
$\mathcal{O}_{11}$ & neutron   & 50.2 & $4.8\times10^{3}$ \\
\hline
$\mathcal{O}_{4}$  & isoscalar & 6.0  & 92.5 \\
$\mathcal{O}_{4}$  & proton    & 1.4  & 20.6 \\
$\mathcal{O}_{4}$  & neutron   & 20.6 & $1.9\times10^{3}$ \\
\hline
$\mathcal{O}_{6}$  & isoscalar & 54.0 & $5.2\times10^{3}$ \\
$\mathcal{O}_{6}$  & proton    & 68.8 & $2.5\times10^{3}$ \\
$\mathcal{O}_{6}$  & neutron   & 43.6 & $4.0\times10^{3}$ \\
\hline
\end{tabular}
\caption{Factor by which the strongest limit on the coupling is relaxed for $m_\phi=10$~MeV and $m_\phi=1$~MeV, relative to the contact-interaction limit. The strongest limit is the minimum over $m_\chi\geq20$~GeV of the combined limit on $c_i$ (LZ, PICO-60 and IceCube).}
\label{tab:relaxation}
\end{table}
\begin{figure}[h]
\centering
\includegraphics[width=\textwidth]{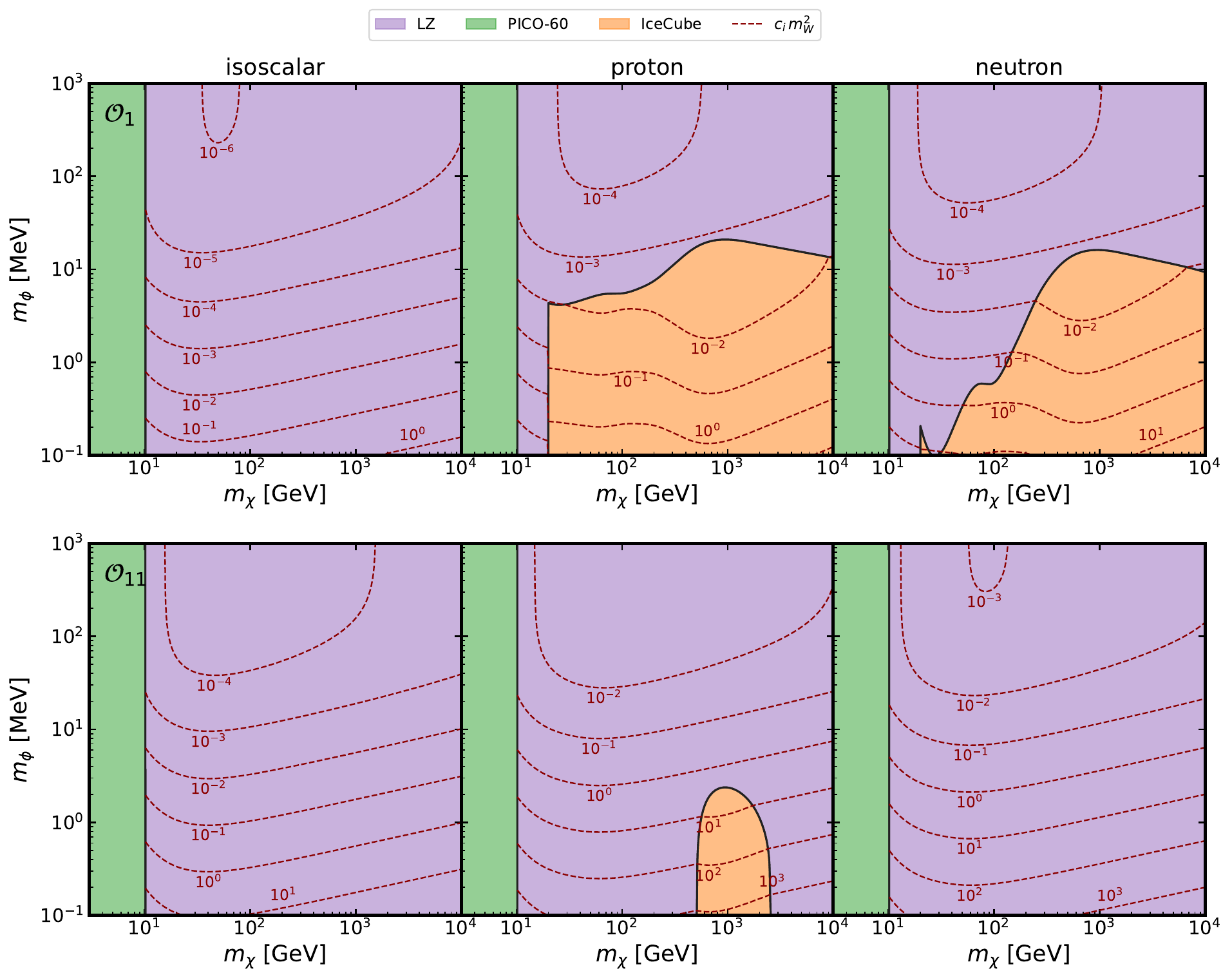}
\caption{Experiment with the strongest upper limit in the $(m_\chi,m_\phi)$ plane for $\mathcal{O}_1$ (top) and $\mathcal{O}_{11}$ (bottom), for the isoscalar, proton and neutron couplings. The colors show LZ (purple), PICO-60 (green) and IceCube (orange), and the black lines mark the boundaries between them. PICO-60 leads below 9~GeV, where LZ has no limit, and IceCube is considered for $m_\chi\geq 20$~GeV. The dashed contours show the strongest upper limit on the coupling, $c_i\,m_W^2$, where $c_i$ is $c_i^{\rm iso}$, $c_i^{p}$ or $c_i^{n}$ in the three columns. They are not shown in the PICO-60 region, where the limit weakens by several orders of magnitude within a narrow mass range close to the PICO-60 threshold, and the contours cannot be resolved.}
\label{fig:map_o1_o11}
\end{figure}

\begin{figure}[h]
\centering
\includegraphics[width=\textwidth]{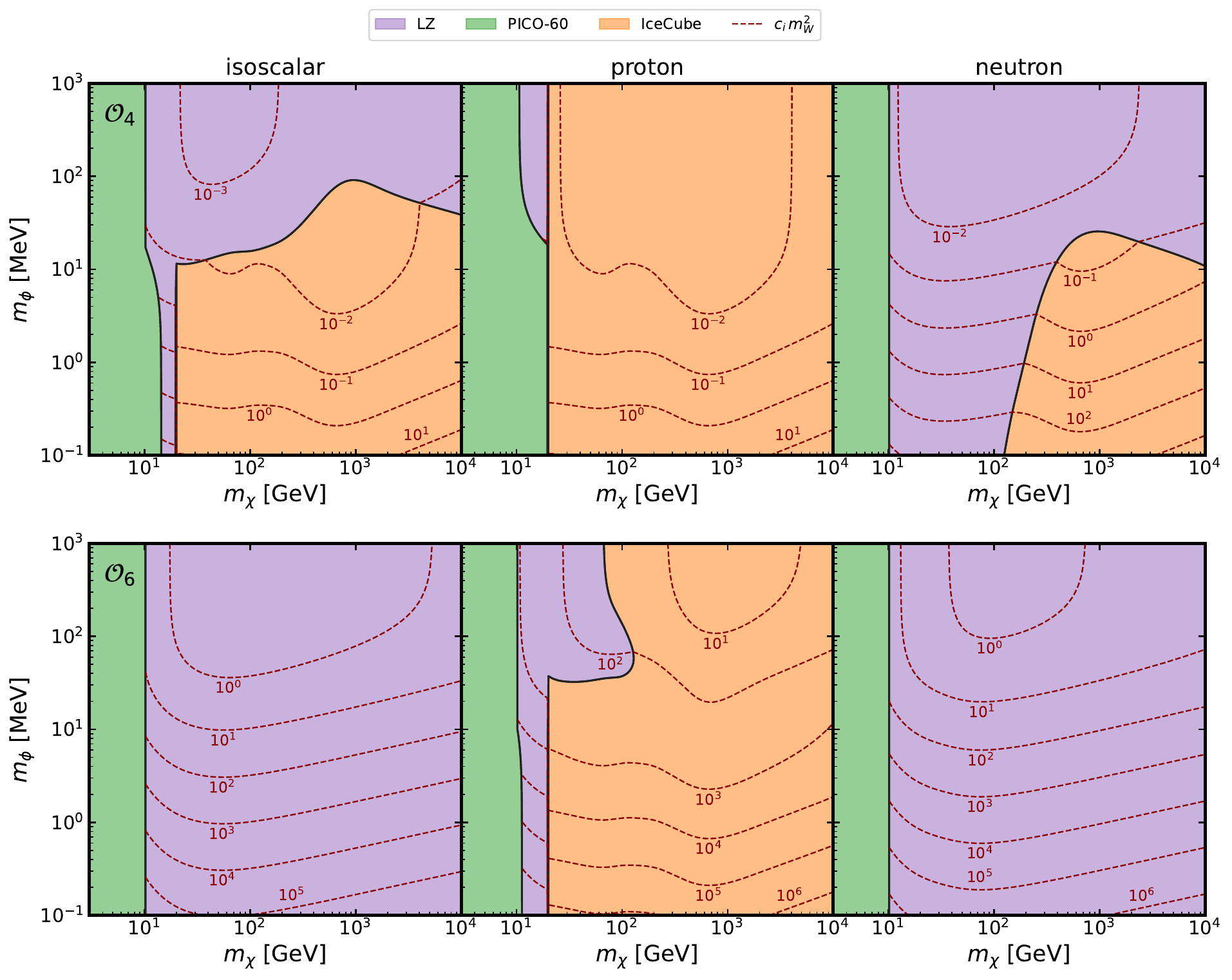}
\caption{Same as Fig.~\ref{fig:map_o1_o11} for $\mathcal{O}_4$ (top) and $\mathcal{O}_{6}$ (bottom). Here PICO-60 also leads above $9$ GeV, at light mediators.}
\label{fig:map_o4_o6}
\end{figure}
\subsection{Leading experiment in the $(m_\chi,m_\phi)$ plane}
\label{subsec:map}

We extend our analysis to the $(m_\chi,m_\phi)$ plane, showing in Fig.~\ref{fig:map_o1_o11} which experiment gives the strongest limit on $c_1^{\rm iso}m^2_W$, $c_1^{p}m^2_W$ and $c_1^{n}m^2_W$, and the value of the limit, at each point (and similarly for $\mathcal{O}_{11}$). For large $m_\phi$ the result is the contact limit, in which LZ leads in all six panels, and PICO-60 leads only for $m_\chi\lesssim 9$~GeV. For the isoscalar direction this remains true down to $m_\phi=0.1$~MeV for both operators.

The proton and neutron couplings change with $m_\phi$. For $\mathcal{O}_1$ with proton couplings, IceCube leads below $m_\phi\simeq 4$~MeV at $m_\chi=20$~GeV, and the boundary rises to $m_\phi\simeq 20$~MeV at $m_\chi\simeq 1$~TeV and decreases to $\simeq 13$~MeV at $m_\chi=10$~TeV. For neutron couplings the boundary has a similar shape at large $m_\chi$ ($m_\phi\simeq 15$~MeV), but at low masses IceCube leads only for $m_\phi\lesssim 0.6$~MeV at $m_\chi=100$~GeV, and only at the smallest $m_\phi$ shown for $m_\chi\lesssim 30$~GeV. For $\mathcal{O}_{11}$ the only region where IceCube leads is for proton couplings, at $500~\mathrm{GeV}\lesssim m_\chi\lesssim 2.5~\mathrm{TeV}$ and $m_\phi\lesssim 2$~MeV.

Figure~\ref{fig:map_o4_o6} shows the same maps for $\mathcal{O}_4$ and $\mathcal{O}_6$. For $\mathcal{O}_4$ with proton couplings, IceCube leads for $m_\chi\gtrsim 20$~GeV over the entire plane, including the contact limit. For the isoscalar direction LZ leads in the contact limit, but IceCube leads for $m_\phi\lesssim 11$~MeV at $m_\chi=20$~GeV, and the boundary rises to $m_\phi\simeq 90$~MeV at $m_\chi\simeq 1$~TeV and decreases to $\simeq 40$~MeV at $m_\chi=10$~TeV. For neutron couplings IceCube leads for $m_\chi\gtrsim 130$~GeV at the smallest $m_\phi$ shown, and the boundary reaches $m_\phi\simeq 25$~MeV at $m_\chi\simeq 1$~TeV and $\simeq 10$~MeV at $m_\chi=10$~TeV. For $\mathcal{O}_6$ with proton couplings IceCube leads in most of the plane, and LZ leads only for $m_\chi\lesssim 100$~GeV and $m_\phi\gtrsim 35$~MeV. In the contact limit, IceCube leads for $m_\chi\gtrsim 70$~GeV, so for $m_\phi\lesssim 35$~MeV a light mediator makes IceCube the leading experiment also at lower masses. For $\mathcal{O}_6$ with isoscalar and neutron couplings, LZ leads in the whole plane, apart from the PICO-60 region at low masses.

Therefore, the mediator changes which experiment is most sensitive and not only the size of the couplings, for $m_\phi$ up to a few tens of MeV. An analysis in the contact limit would miss the regions where IceCube leads only for a light mediator: the proton and neutron couplings of $\mathcal{O}_1$, the proton coupling of $\mathcal{O}_{11}$, the isoscalar and neutron couplings of $\mathcal{O}_4$, and the proton coupling of $\mathcal{O}_6$ at low masses. The maps for the remaining operators are given in Appendix~\ref{app:remaining}.

\section{Conclusions}
\label{sec:conclusions}
We studied the impact of a finite-mass mediator on DM-nucleon scattering in the NREFT framework. We compared the LZ and PICO-60 limits with recent data from IceCube, including interference between proton and neutron couplings. In the contact interaction limit LZ dominates for $m_\chi \gtrsim 9$ GeV for almost all the considered operators, while PICO-60 leads at lighter masses. The exceptions are proton couplings, where IceCube leads over LZ for SD interactions ($\mathcal{O}_4$) and, at higher masses, for momentum-dependent SD interactions ($\mathcal{O}_6$), and in some mass ranges for some of the remaining operators, including other couplings (Appendix~\ref{app:remaining}).

Introducing a light mediator with a mass of up to a few tens of MeV changes this picture considerably. IceCube provides the strongest limits in parts of the parameter space for proton and neutron couplings for SI interactions ($\mathcal{O}_1$), for proton couplings of momentum-dependent SI interactions ($\mathcal{O}_{11}$), for isoscalar and neutron couplings for SD interactions ($\mathcal{O}_4$), and for proton couplings of momentum-dependent SD interactions ($\mathcal{O}_6$) at lower masses. These regions are absent in the contact interaction analysis. In this regime, the LZ limits are relaxed more than the IceCube ones, since the typical momentum transfer in solar capture is lower than in xenon detectors.

We find that the experiment providing the strongest constraint depends not only on the mediator mass but also on the interaction operator and the direction in the isospin plane. A limit on one coupling, with the other coupling fixed to zero, can differ substantially from the corresponding limit when the other coupling is allowed to vary and potentially cancel its contribution. The corresponding results for the remaining operators are shown in Appendix~\ref{app:remaining}.

In our analysis, we assume capture-annihilation equilibrium in the Sun, consider the $\tau^+\tau^-$ annihilation channel (the $W^+W^-$ and $b\bar b$ channels are discussed in Appendix~\ref{app:expinput}), and study one operator at a time. We provide our limits in the data release, along with a numerical tool for comparing them with other models.

\section*{Acknowledgments}
I am grateful to Stefano Scopel for in-depth discussions about DD and NREFT, which extended my understanding, and to Sunghyun Kang for clarifying the recent IceCube data.

\appendix
\section{Experimental inputs}
\label{app:expinput}
LZ~\cite{LZ:2024zvo} is a dual-phase xenon time projection chamber. We use the result for a 4.2 tonne-year exposure, in which no significant excess over the background is observed. The nuclear-recoil energy window is 2--74.5~keV, and we used the efficiency from Fig.~2 of~\cite{LZ:2024zvo}. The experiment is implemented as an upper limit of 1.85 signal events at 90\% C.L., calibrated so that the SI limit reproduces the published minimum of $2.2\times10^{-48}$~cm$^2$ at 40~GeV (Fig.~5 of~\cite{LZ:2024zvo}).

PICO-60~\cite{pico60_2019} is a bubble chamber threshold experiment with target material $\mathrm{C_3F_8}$. Two bins with thresholds of 2.45 keV and 3.3 keV are considered, with exposures of 1404 and 1167 kg days, respectively. The first bin contains 3 observed events with an expected background of 1.0 events, and in the second bin no candidate event is observed. The nucleation probabilities for both bins are taken from Fig.~3 of~\cite{pico60_2019}.

\begin{figure}[t!]
\centering
\includegraphics[width=0.92\textwidth]{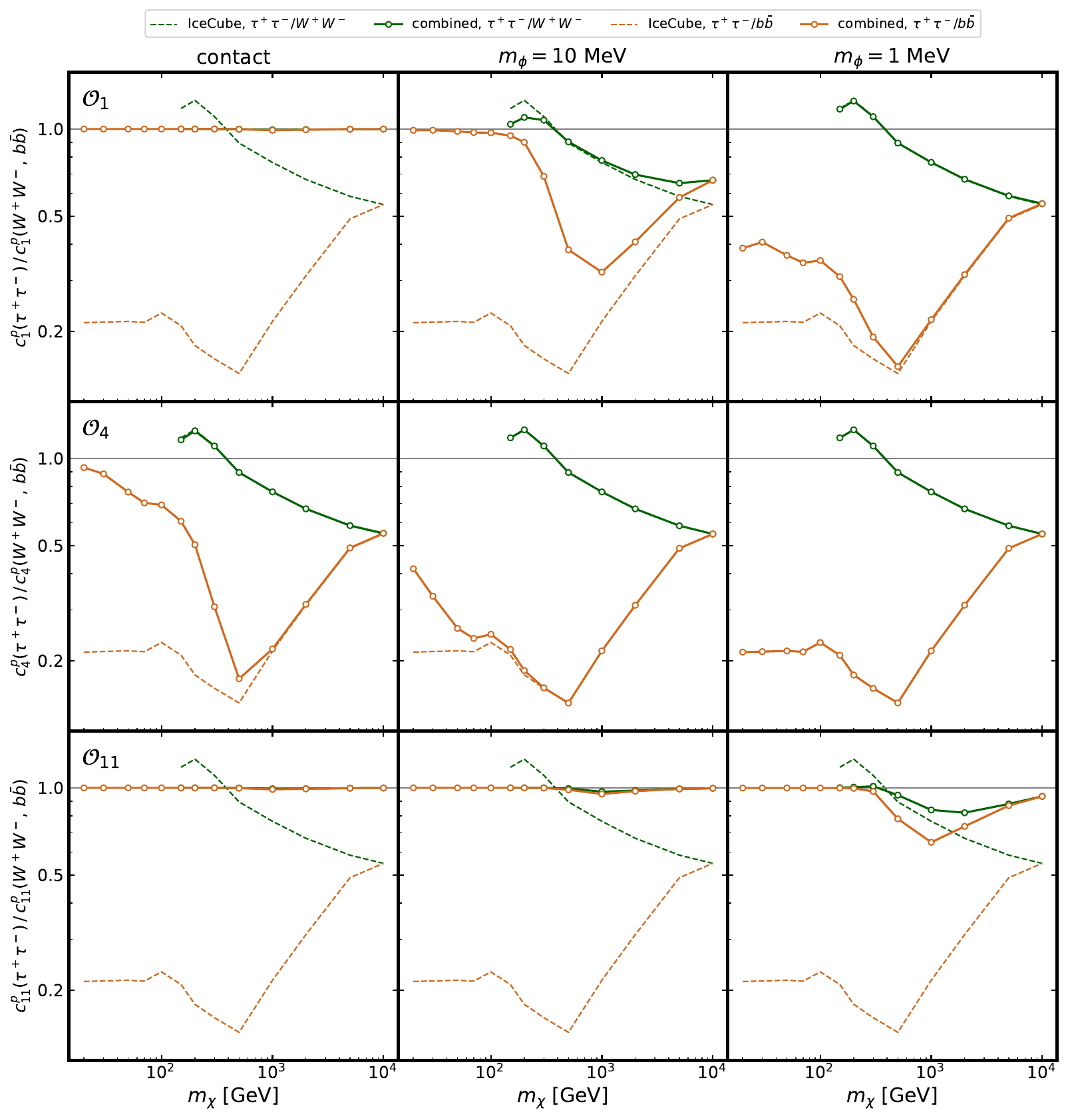}
\caption{Ratio of the limits on $c^p_i$ obtained with the $\tau^+\tau^-$ annihilation channel to those obtained with $W^+W^-$ and $b\bar{b}$, for $\mathcal{O}_1$, $\mathcal{O}_4$ and $\mathcal{O}_{11}$. Solid lines with circles represent combined (LZ, PICO-60 and IceCube), and dashed lines are for IceCube alone. A ratio below 1 means that the $\tau^+\tau^-$ limit is stronger.}
\label{fig:channel_ratio}
\end{figure}

IceCube searches for neutrinos from DM annihilation in the Sun and has recently released the results of 10 years of data~\cite{IceCube:2025fcu}. We use the $\tau^+\tau^-$ channel, which gives the strongest limit among the $b\bar b$, $W^+W^-$ and $\tau^+\tau^-$ channels, leaving aside direct DM annihilation into neutrinos. The limit on the annihilation rate $\Gamma^{\rm lim}_{\rm ann}$ is not published. We estimate it from the published 90\% C.L. limit on the SD DM--proton cross section for this channel. Assuming equilibrium between capture and annihilation, the capture rate $C_\odot$ computed for a SD proton interaction with the cross section at the limit gives $\Gamma^{\rm lim}_{\rm ann}=C_\odot/2$. The resulting $\Gamma^{\rm lim}_{\rm ann}$ for the three channels is provided in the data release, and the dependence of our limits on the channel is shown in Fig.~\ref{fig:channel_ratio} for $\mathcal{O}_1,\mathcal{O}_{4}$, and $\mathcal{O}_{11}$ as examples for which IceCube leads for some values of $m_\chi$ and $m_\phi$.

\section{Limits for the remaining operators}
\label{app:limits}

Table~\ref{tab:cmax} gives the combined upper limits on $c_i^{\rm iso}m_W^2$, $c_i^{p}m_W^2$ and $c_i^{n}m_W^2$ at $m_\chi=100$~GeV for each of the remaining operators, in the contact limit and for $m_\phi=10$~MeV and 1~MeV, where the limit on $c_i^{p}$ and $c_i^{n}$ includes proton--neutron interference.
The leading experiment in the $(m_\chi,m_\phi)$ plane is shown in Appendix~\ref{app:remaining}. Table~\ref{tab:allop_interf} gives the weakening of the limits when the interference between operators is included.
\begin{table}[h]
\centering
\resizebox{\textwidth}{!}{%
\begin{tabular}{lccccccccc}
\toprule
 & \multicolumn{3}{c}{isoscalar} & \multicolumn{3}{c}{proton} & \multicolumn{3}{c}{neutron} \\
\cmidrule(lr){2-4}\cmidrule(lr){5-7}\cmidrule(lr){8-10}
 & contact & $\mphi=10\MeV$ & $\mphi=1\MeV$ & contact & $\mphi=10\MeV$ & $\mphi=1\MeV$ & contact & $\mphi=10\MeV$ & $\mphi=1\MeV$ \\
\midrule
$\mathcal{O}_{3}$  & $1.4\times10^{-3}$ & $7.9\times10^{-2}$ & $7.7\times10^{0}$ & $3.8\times10^{-2}$ & $2.2\times10^{0}$ & $2.1\times10^{2}$ & $2.5\times10^{-2}$ & $1.4\times10^{0}$ & $1.3\times10^{2}$ \\
$\mathcal{O}_{5}$  & $3.0\times10^{-2}$ & $1.1\times10^{0}$ & $1.1\times10^{2}$ & $1.5\times10^{-1}$ & $8.5\times10^{0}$ & $8.3\times10^{2}$ & $9.6\times10^{-2}$ & $5.8\times10^{0}$ & $5.6\times10^{2}$ \\
$\mathcal{O}_{7}$  & $7.7\times10^{-1}$ & $3.7\times10^{0}$ & $4.3\times10^{1}$ & $3.0\times10^{0}$ & $3.8\times10^{0}$ & $4.3\times10^{1}$ & $8.1\times10^{-1}$ & $1.9\times10^{1}$ & $1.7\times10^{3}$ \\
$\mathcal{O}_{8}$  & $2.1\times10^{-3}$ & $5.6\times10^{-2}$ & $5.3\times10^{0}$ & $1.3\times10^{-2}$ & $5.3\times10^{-1}$ & $3.6\times10^{1}$ & $8.6\times10^{-3}$ & $3.6\times10^{-1}$ & $2.6\times10^{1}$ \\
$\mathcal{O}_{9}$  & $1.6\times10^{-2}$ & $5.4\times10^{-1}$ & $3.9\times10^{1}$ & $4.1\times10^{-1}$ & $2.1\times10^{0}$ & $4.8\times10^{1}$ & $2.1\times10^{-2}$ & $5.6\times10^{-1}$ & $5.2\times10^{1}$ \\
$\mathcal{O}_{10}$ & $8.0\times10^{-3}$ & $3.3\times10^{-1}$ & $2.6\times10^{1}$ & $2.8\times10^{-1}$ & $1.5\times10^{0}$ & $3.4\times10^{1}$ & $1.0\times10^{-2}$ & $3.4\times10^{-1}$ & $3.2\times10^{1}$ \\
$\mathcal{O}_{12}$ & $2.4\times10^{-4}$ & $9.7\times10^{-3}$ & $9.3\times10^{-1}$ & $6.4\times10^{-3}$ & $2.8\times10^{-1}$ & $2.6\times10^{1}$ & $4.1\times10^{-3}$ & $1.7\times10^{-1}$ & $1.6\times10^{1}$ \\
$\mathcal{O}_{13}$ & $7.0\times10^{-1}$ & $3.7\times10^{1}$ & $3.6\times10^{3}$ & $2.0\times10^{1}$ & $1.1\times10^{3}$ & $2.6\times10^{4}$ & $4.9\times10^{0}$ & $2.4\times10^{2}$ & $6.9\times10^{3}$ \\
$\mathcal{O}_{14}$ & $2.3\times10^{1}$ & $7.5\times10^{2}$ & $2.5\times10^{4}$ & $5.0\times10^{2}$ & $1.4\times10^{3}$ & $2.6\times10^{4}$ & $2.9\times10^{1}$ & $8.0\times10^{2}$ & $7.6\times10^{4}$ \\
$\mathcal{O}_{15}$ & $3.0\times10^{-2}$ & $2.2\times10^{0}$ & $2.1\times10^{2}$ & $7.9\times10^{-1}$ & $5.7\times10^{1}$ & $5.6\times10^{3}$ &$5.3\times10^{-1}$ & $3.7\times10^{1}$ & $3.6\times10^{3}$ \\
\bottomrule
\end{tabular}}
\caption{Combined 90\% CL upper limits on $c_i^{\rm iso}m_W^2$, $c_i^{p}m_W^2$ and $c_i^{n}m_W^2$ for the operators not shown in the main text, at
$\mchi=100\GeV$, in the contact limit and for $m_\phi=10$ and 1~MeV. The limits on $c^p_i$ and $c^n_i$ include proton--neutron interference.}
\label{tab:cmax}
\end{table}
\begin{table}[h]
\centering
\begin{tabular}{lccc}
\hline
 & contact & $m_\phi = 10$ MeV & $m_\phi = 1$ MeV \\
\hline
$\mathcal{O}_4$--$\mathcal{O}_5$ & 1.02 & 1.03 & 1.03 \\
$\mathcal{O}_8$--$\mathcal{O}_9$ & 1.10 & 1.08 & 1.07 \\
$\mathcal{O}_4$--$\mathcal{O}_6$ & 1.21 & 1.17 & 1.16 \\
$\mathcal{O}_4$--$\mathcal{O}_5$--$\mathcal{O}_6$ & 1.22 & 1.21 & 1.20 \\
$\mathcal{O}_{12}$--$\mathcal{O}_{15}$ & 2.19 & 1.75 & 1.68 \\
$\mathcal{O}_1$--$\mathcal{O}_3$ & 2.97 & 1.58 & 1.15 \\
$\mathcal{O}_{11}$--$\mathcal{O}_{15}$ & 3.96 & 2.28 & 2.19 \\
$\mathcal{O}_{11}$--$\mathcal{O}_{12}$ & 9.58 & 6.02 & 2.25 \\
\hline
\end{tabular}
\caption{Factor by which the limits $c^p_i$ and $c^n_i$ are weakened when the interference between the operators of each set is included at $m_\chi = 100$ GeV. The entry is the largest value among the operators of the set and the two couplings. The columns give the mediator mass.}
\label{tab:allop_interf}
\end{table}
\FloatBarrier

\section{Leading experiment for the remaining operators}
\label{app:remaining}
\begin{figure}[h]
\centering
\includegraphics[width=0.88\textwidth]{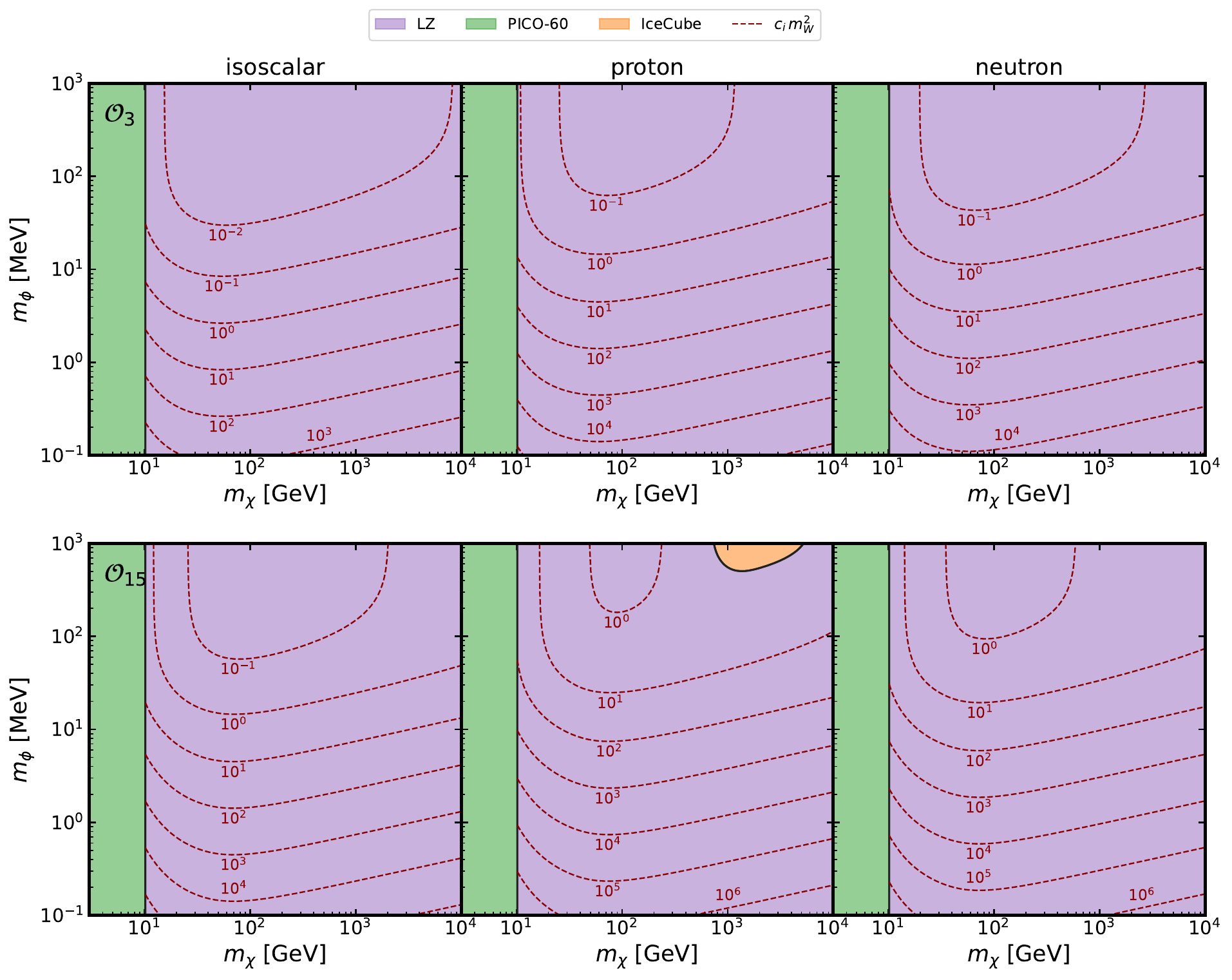}
\caption{Same as Fig.~\ref{fig:map_o1_o11} for $\mathcal{O}_3$ (top) and $\mathcal{O}_{15}$ (bottom).}
\label{fig:map_o3_o15}
\end{figure}

\begin{figure}[h]
\centering
\includegraphics[width=0.88\textwidth]{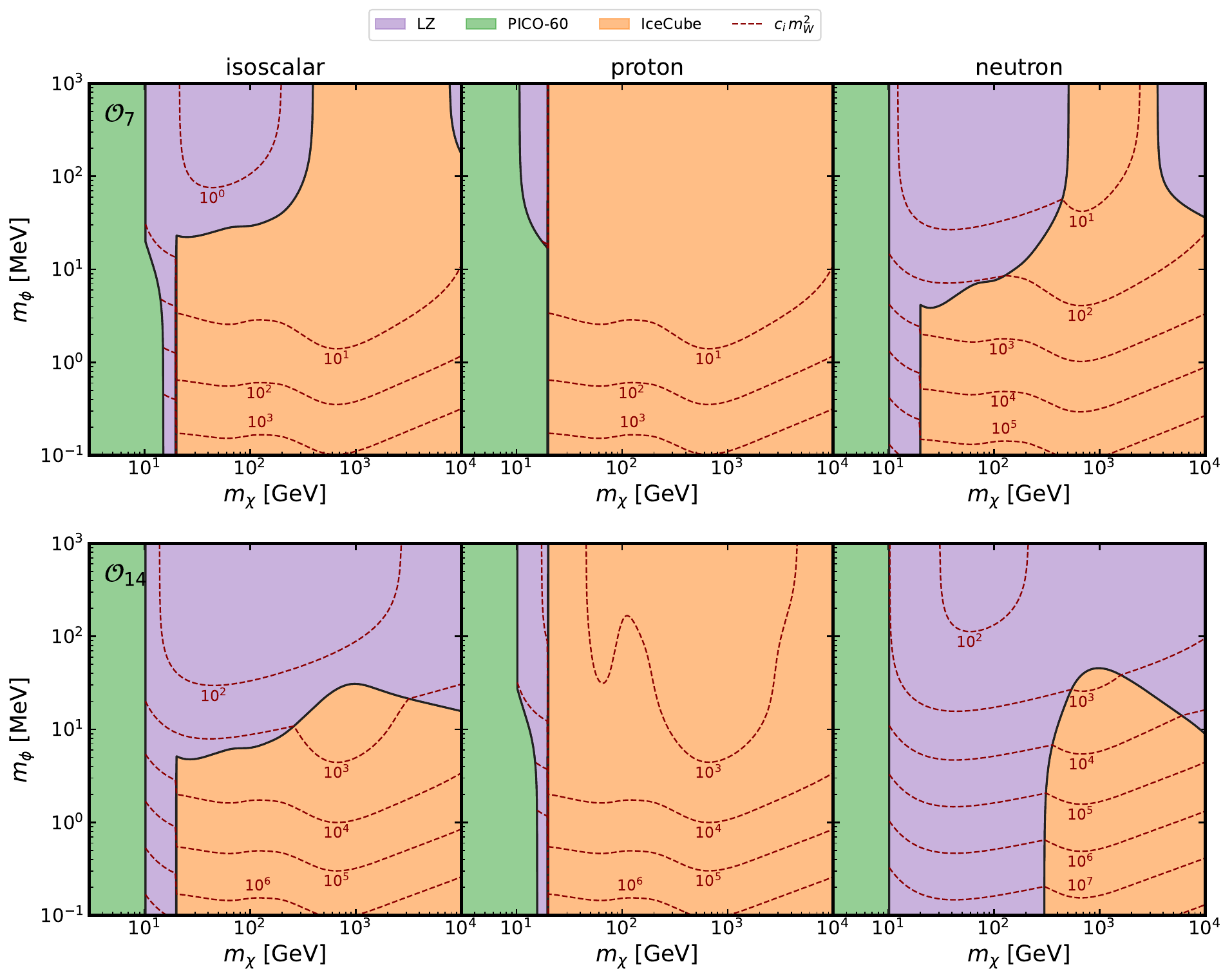}
\caption{Same as Figure~\ref{fig:map_o1_o11} for $\mathcal{O}_7$ (top) and $\mathcal{O}_{14}$ (bottom).}
\label{fig:map_o7_o14}
\end{figure}

\begin{figure}[p]
\centering
\includegraphics[width=0.88\textwidth]{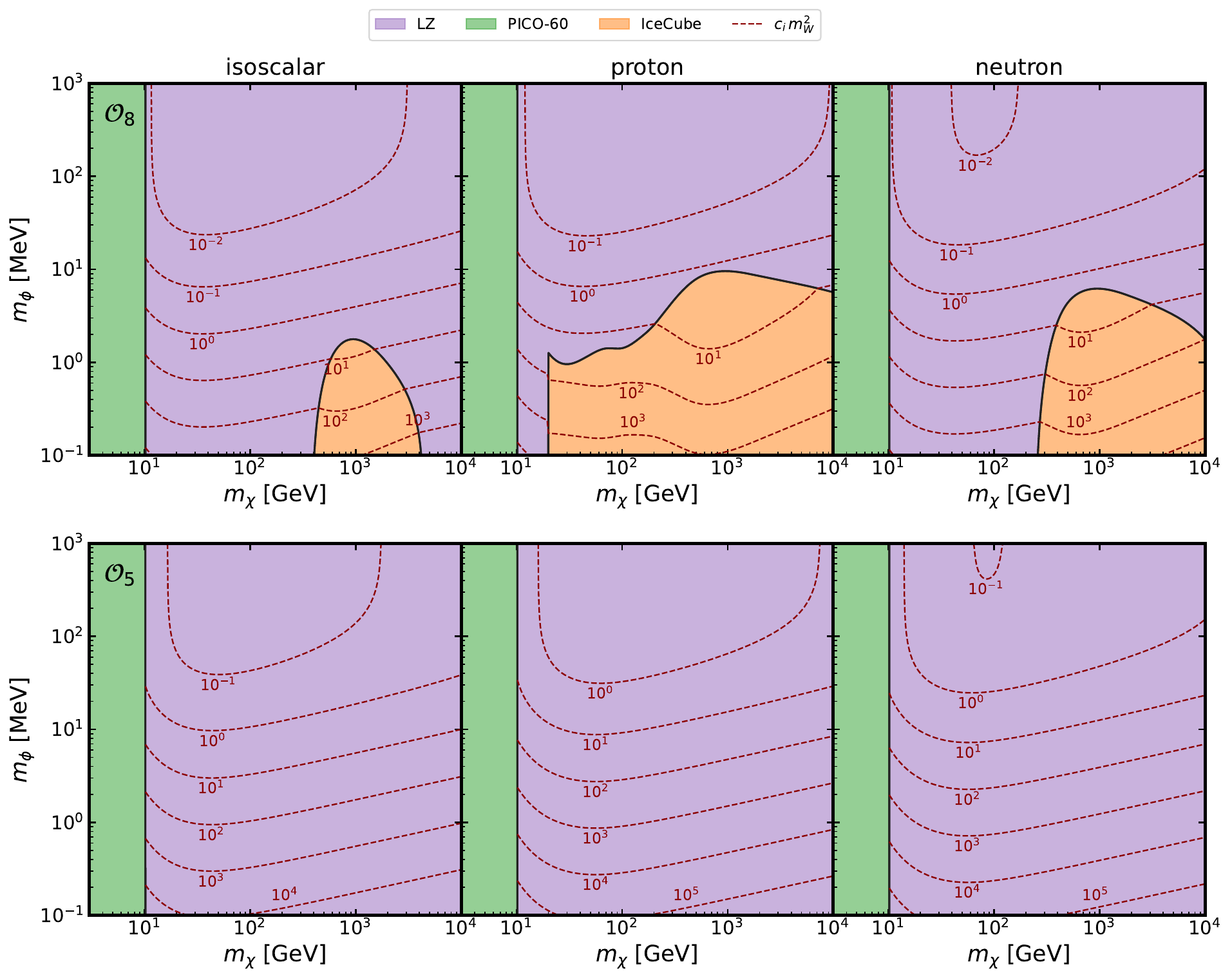}
\caption{Same as Figure~\ref{fig:map_o1_o11} for $\mathcal{O}_8$ (top) and $\mathcal{O}_5$ (bottom).}
\label{fig:map_o8_o5}
\end{figure}

\begin{figure}[p]
\centering
\includegraphics[width=0.88\textwidth]{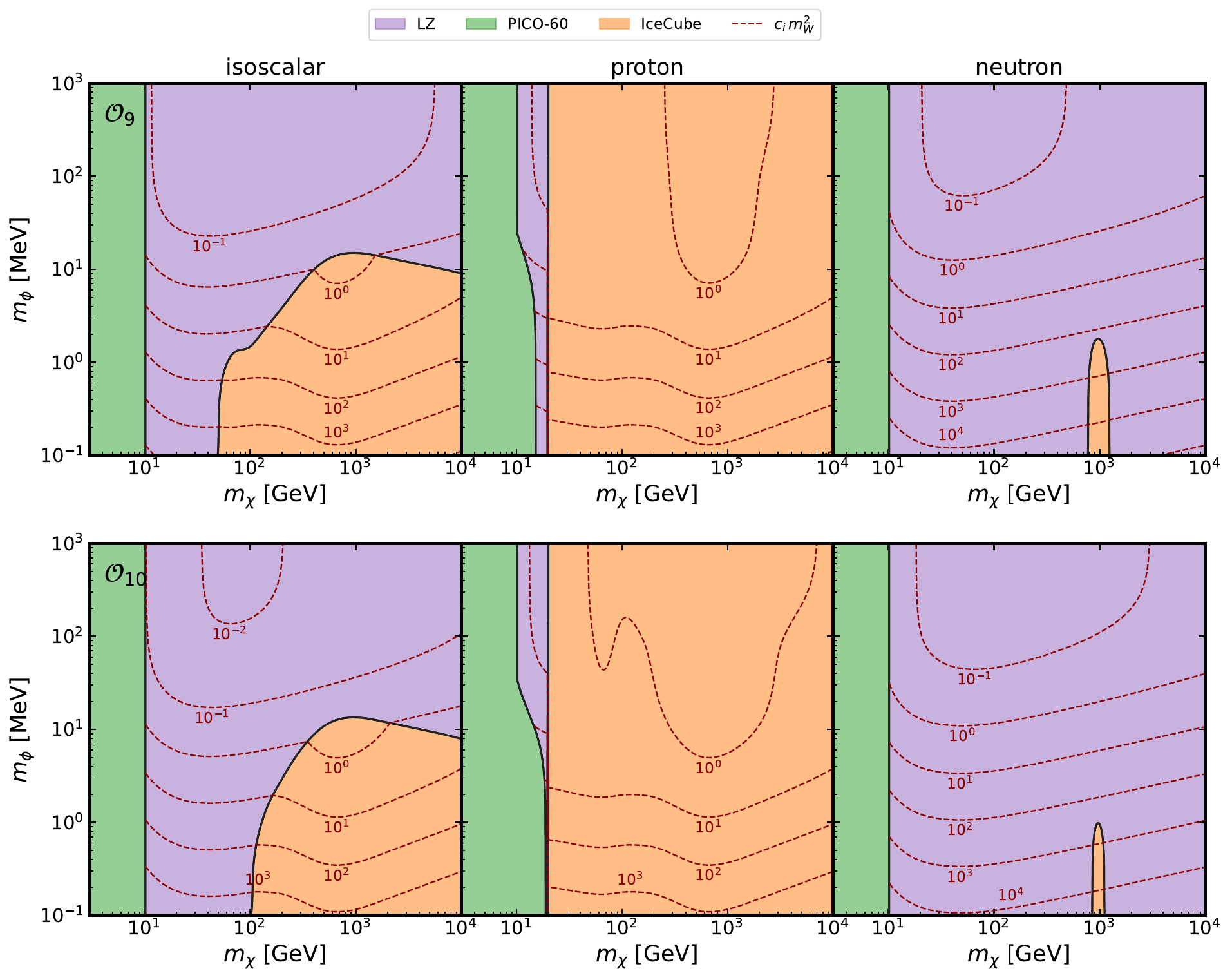}
\caption{Same as Figure~\ref{fig:map_o1_o11} for $\mathcal{O}_{9}$ (top) and $\mathcal{O}_{10}$ (bottom).}
\label{fig:map_o9_o10}
\end{figure}

\begin{figure}[p]
\centering
\includegraphics[width=0.88\textwidth]{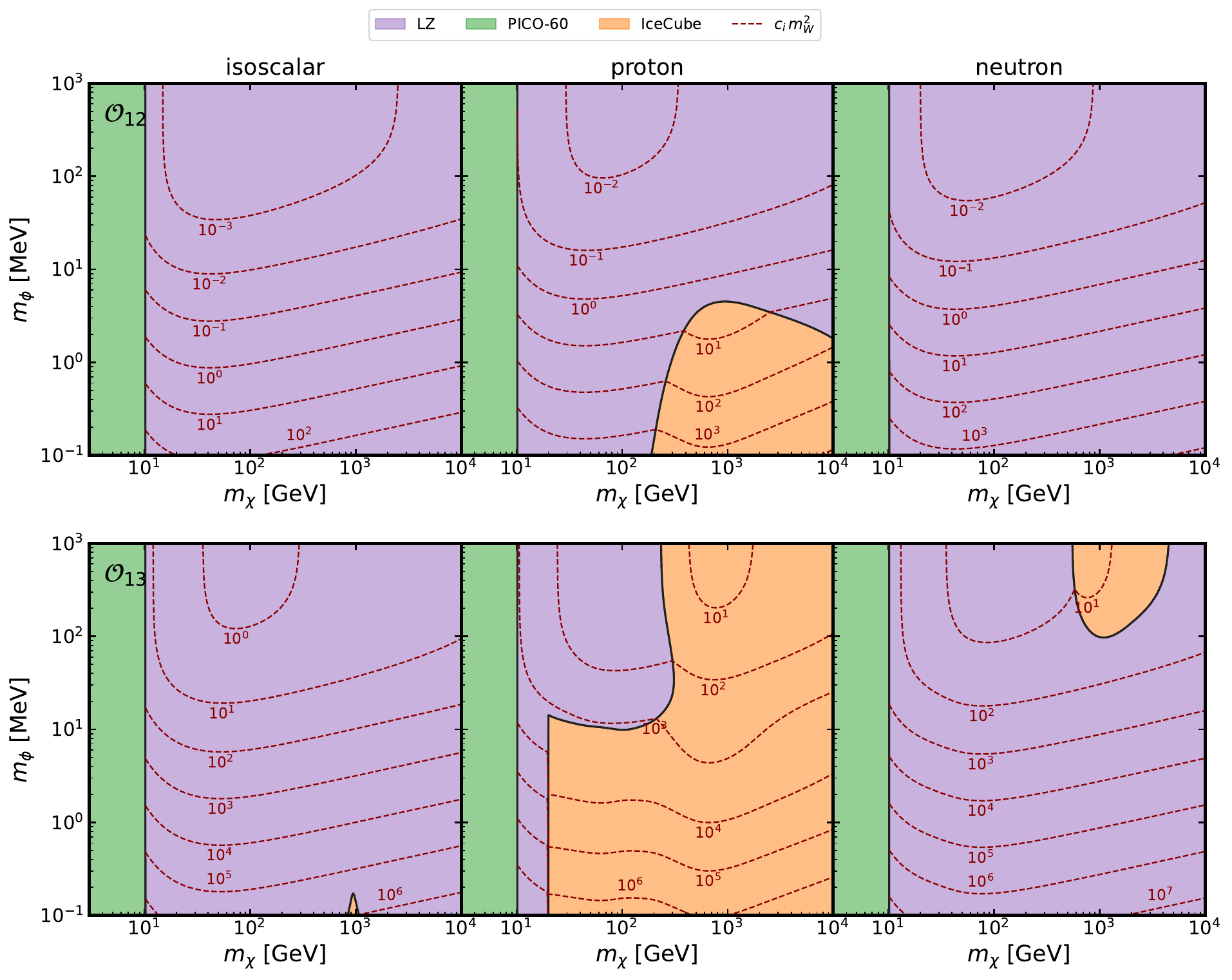}
\caption{Same as Figure~\ref{fig:map_o1_o11} for $\mathcal{O}_{12}$ (top) and $\mathcal{O}_{13}$ (bottom).}
\label{fig:map_o12_o13}
\end{figure}

Figures~\ref{fig:map_o3_o15} to~\ref{fig:map_o12_o13} show, for the remaining pairs of operators, which experiment gives the strongest upper limit on the coupling at each point of the $(m_\chi,m_\phi)$ plane, for the isoscalar, proton and neutron couplings, in the same format as Fig.~\ref{fig:map_o1_o11}. The limits as a function of $m_\chi$ and $m_\phi$ for these operators are provided in the data release.

\FloatBarrier


\providecommand{\href}[2]{#2}\begingroup\raggedright\endgroup

\end{document}